\documentclass[runningheads,a4paper]{llncs}

\usepackage{amssymb}
\usepackage{graphicx}
\usepackage{url}
\usepackage{amsmath}
\usepackage{algorithm}
\usepackage{algpseudocode}
\usepackage{placeins}

\let\oldsim\sim 
\renewcommand{\sim}{{\oldsim}}

\algnewcommand{\LeftComment}[1]{\Statex \(\triangleright\) #1}

\begin{document}

\title{Beyond The Natural Range Of Unambiguous-SAT}

\titlerunning{Beyond The Natural Range of Unambiguous-SAT}

\author{Tayfun Pay}

\authorrunning{Tayfun Pay}

\urldef{\mailsa}\path|tpay@gradcenter.cuny.edu|

\institute{{ \mailsa}}

\maketitle

\begin{abstract}

We investigate the relationship between clause counts and the number of satisfying truth assignments of Boolean formulas in Precise Conjunctive Normal Form (PCNF) through combinatorial counting principles. Extending our previous results, we establish a sound and complete algorithm for deciding Unambiguous-SAT within its natural range in linear time. We introduce the Gamma function, $\Gamma_n(s)=3^n-2^n\sum_{i=0}^{s-1}2^{-w(i)}$, where $w(i)$ denotes the binary Hamming weight of $i$, and prove that it determines the greatest number of distinct clauses simultaneously satisfiable by $s$ distinct truth assignments. The resulting Gamma hierarchy characterizes the maximum number of satisfying truth assignments permitted by a given clause count, establishes the natural ranges of some promise SAT problems, and identifies the endpoints of Yes-instances for SAT problems associated with various syntactic and semantic complexity classes. We establish additional counting properties and structural theorems leading to a sound and complete polynomial time algorithm for the natural range of Promise-UP$_n$-SAT, which asks whether a formula is satisfiable under the promise of at most $n$ satisfying truth assignments, where $n$ is the number of variables. This algorithm recovers all satisfying truth assignments. Both of our algorithms rely on counting principles, including clause, variable, and signed literal counts, rather than conventional satisfiability solving or model counting procedures. Finally, we present the following conjecture: there exists a collection of deterministic algorithms, whose number is polynomially bounded with respect to $n$, that collectively cover the entire Gamma hierarchy, where each algorithm employs counting principles as its underlying mathematical framework and determines the complete set of satisfying truth assignments within its designated range in subexponential time.

\end{abstract}

\section{Introduction}

The relationship between the number of clauses in a Boolean formula and the number of its satisfying truth assignments provides a way to investigate satisfiability through counting properties. For Boolean formulas in Precise Conjunctive Normal Form (PCNF), where clauses are distinct and nonempty, and each clause contains distinct variables in either complemented or uncomplemented form, the number of possible clauses is determined by the number of variables. Previous results established in \cite{P23} showed that a PCNF formula on $n$ variables can contain at most $m(n)=3^n-1$ distinct clauses, that satisfiability is possible only when $M\leq f(n)=3^n-2^n$, and that formulas with more than $g(n)=3^n-2^n-2^{n-1}$ clauses have at most one satisfying truth assignment. The interval $g(n)<M\leq f(n)$ is therefore the natural range of Unambiguous-SAT for PCNF formulas, where the promise of at most one satisfying assignment follows directly from the clause count. The significance of this range becomes particularly apparent when considering the Valiant-Vazirani theorem \cite{VV85}, which established that ${\bf NP}\subseteq{\bf RP}^{\text{Unambiguous-SAT}}$. This means that if Unambiguous-SAT can be solved in polynomial time, then ${\bf NP}={\bf RP}$.

However, if the Valiant-Vazirani reduction can be modified to produce PCNF formulas that lie within the natural range of Unambiguous-SAT while preserving its polynomial running time and one-sided error guarantees, then a polynomial time algorithm for Unambiguous-SAT restricted to its natural range would likewise imply ${\bf NP}={\bf RP}$. In this work, we establish a sound and complete polynomial time algorithm, with respect to the length of the input, for deciding Unambiguous-SAT within its natural range. Rather than employing conventional satisfiability solving methods, the proposed algorithm relies exclusively on counting principles derived from the structural and combinatorial properties of PCNF formulas.

The clause count characterization of the natural range of Unambiguous-SAT motivates a more general question: given a PCNF formula with $n$ variables and $M$ clauses, what is the maximum number of satisfying truth assignments that can coexist with those clauses? We address this question by introducing the Gamma function $\Gamma_n(s)=3^n-2^n\sum_{i=0}^{s-1}2^{-w(i)}$, where $w(i)$ denotes the binary Hamming weight of $i$. We prove that every PCNF formula with $\Gamma_n(s)$ clauses has at most $s$ satisfying truth assignments and that this upper bound is attainable. Furthermore, a formula with more than $\Gamma_n(s)$ clauses has at most $s-1$ satisfying truth assignments. Consequently, the intervals $\Gamma_n(s+1)<M\leq\Gamma_n(s)$ characterize the maximum number of satisfying truth assignments permitted by the clause count. This hierarchy generalizes the previously established functions $f(n)$ and $g(n)$ and identifies the final points of Yes-instances for Majority-SAT and Exact-Half-SAT. More generally, the Gamma function provides a unified mathematical framework for identifying the natural ranges of some promise SAT problems, as well as for characterizing the ranges of clause counts over which Yes-instances of other SAT problems associated with various complexity classes can occur.

Building upon these results, we consider the Promise-UP$_n$-SAT problem, a generalization of Unambiguous-SAT in which a Boolean formula on $n$ variables is promised to have at most $n$ satisfying truth assignments. The Gamma function establishes its natural range as $\Gamma_n(n+1)<M\leq f(n)$, where the promise is guaranteed solely by the number of clauses. To determine the complete set of satisfying truth assignments of PCNF formulas within this natural range, we introduce Algorithm V. Conventional approaches to exact model counting (\#SAT) include extensions of the Davis-Putnam-Logemann-Loveland (DPLL) procedure that recursively partition the space of truth assignments \cite{BL99}, connected component decomposition that allows independent subformulas to be counted separately \cite{BP00}, component caching and clause learning that avoid redundant computations and exclude conflicting partial truth assignments \cite{SBBKP04}, knowledge compilation that transforms Boolean formulas into representations that facilitate model counting \cite{D01}, and counting methods based on the inclusion-exclusion principle that determine the number of satisfying truth assignments through the cardinalities of unions and intersections of sets of truth assignments \cite{I89}\cite{L92}.

In contrast to these approaches, the mathematical foundations of Algorithm V arise from the combinatorial relationship between signed-literal occurrence counts, the number of variables, the number of clauses, and the upper bounds on the number of satisfying truth assignments established by the Gamma function. We establish necessary counting conditions for satisfiability and a structural dichotomy that characterizes the recovery of satisfying truth assignments either directly from signed-literal occurrence counts or through recursive reductions. These reductions are performed by retaining the clauses containing a particular signed literal and removing that literal from the retained clauses, rather than by partitioning the space of truth assignments or decomposing the formula into independent components. The Gamma function provides the mathematical criteria for selecting such reductions, eliminating reductions that cannot yield satisfying truth assignments, and establishing strictly decreasing upper bounds on the number of satisfying truth assignments in successive recursive calls. Although Algorithm V employs memoization to avoid redundant computations, its underlying mathematical framework does not rely on the aforementioned conventional model-counting procedures. We prove that Algorithm V is sound and complete throughout the natural range of Promise-UP$_n$-SAT, determines both the exact number and the complete set of satisfying truth assignments, and runs in polynomial time with respect to the length of the input.

\section{Previous Results on the Natural Range of Unambiguous-SAT}

We begin by recalling the definitions of Conjunctive Normal Form and Precise
Conjunctive Normal Form used in \cite{P23}.

\begin{definition}
A Boolean formula in Conjunctive Normal Form (CNF) consists of a conjunction of clauses, where each clause is a disjunction of literals.
\end{definition}

A literal is either a variable or its complement. A Boolean formula is satisfiable if there exists a truth assignment to its variables that makes the formula evaluate to True. Otherwise, the formula is unsatisfiable.

\begin{definition}
A Boolean formula in Precise Conjunctive Normal Form (PCNF) consists of a conjunction of distinct nonempty clauses, where each clause is a disjunction of distinct literals and does not contain both a variable and its complement.
\end{definition}

Thus, PCNF does not allow repetition of clauses within a formula or repetition of variables within a clause, whether in complemented or uncomplemented form. Clauses are regarded as sets of signed literals, so two clauses differing only in the ordering of their literals are considered identical. Throughout this work, unless otherwise specified, $n$ denotes the number of distinct variables occurring in the formula and $M$ denotes the number of clauses, with $n\geq1$ and $M\geq1$.

The total number of possible clauses in a Boolean formula in PCNF, the final point of satisfiability, and the final point of double satisfiability were established in \cite{P23} with respect to the number of variables. Several additional counting properties involving variables and literals were also established. We restate the relevant results here without proof.

\begin{theorem}
A Boolean formula in Precise Conjunctive Normal Form can have up to $m(n)=\sum_{i=1}^{n}2^i\binom{n}{i}$ different clauses, where $n$ is the number of variables.
\end{theorem}

The function $m(n)$ simplifies to $m(n)=3^n-1$.

\begin{theorem}
If a Boolean formula in Precise Conjunctive Normal Form has more than $f(n)=\sum_{i=1}^{n}2^i\binom{n}{i}-\sum_{i=1}^{n}\binom{n}{i}$ clauses, then it has no satisfying truth assignment.
\end{theorem}

The function $f(n)$ simplifies to $f(n)=3^n-2^n$. This is the final point of satisfiability.

\begin{theorem}
If a Boolean formula in Precise Conjunctive Normal Form has more than $g(n)=\sum_{i=1}^{n}2^i\binom{n}{i}-\sum_{i=1}^{n}\binom{n}{i}-\sum_{i=0}^{n-1}\binom{n-1}{i}$ clauses, then it has either a unique satisfying truth assignment or no satisfying truth assignment.
\end{theorem}

The function $g(n)$ simplifies to $g(n)=3^n-2^n-2^{n-1}$. This is the final point of double satisfiability.

\begin{definition}
The promise in the Unambiguous-SAT problem is that the given Boolean formula in CNF is guaranteed to have a unique satisfying truth assignment or none. When restricted to Boolean formulas in PCNF, the interval $g(n)<M\leq f(n)$ is called the natural range of Unambiguous-SAT, where $M$ is the number of clauses.
\end{definition}

For completeness, we also recall several counting properties established in
\cite{P23}.

\begin{corollary}
If a Boolean formula in Precise Conjunctive Normal Form has a variable, counting both its complemented and uncomplemented forms, that appears more than $v(n)=3^{n-1}+3^{n-1}-2^{n-1}$ times, then it has no satisfying truth assignment. Equivalently, $v(n)=2\cdot 3^{n-1}-2^{n-1}$.
\end{corollary}

\begin{corollary}
The maximum number of times a literal, either a variable or its complement, can appear in a Boolean formula in Precise Conjunctive Normal Form is $p(n)=3^{n-1}$.
\end{corollary}

\begin{corollary}
If a Boolean formula in Precise Conjunctive Normal Form has a variable that appears exactly $p(n)=3^{n-1}$ times and its complement appears more than $q(n)=3^{n-1}-2^{n-1}$ times, then it has no satisfying truth assignment.
\end{corollary}

\section{Additional Counting Properties and a Complete Algorithm for the Natural Range of Unambiguous SAT }

We now establish a counting property of Boolean formulas in PCNF in the natural range of Unambiguous-SAT that leads directly to a complete linear time algorithm. For a literal $l$, let $\operatorname{occ}_F(l)$ denote the number of clauses of a Boolean formula $F$ in which $l$ occurs. Recall that $q(n)=3^{n-1}-2^{n-1}$.

\begin{theorem}
Let $F$ be a satisfiable Boolean formula in PCNF with $n$ variables and $M$ clauses, where $g(n)<M\leq f(n)$, and let $\alpha$ be a satisfying truth assignment of $F$. Then, for every variable $x$, the following hold:

If $\alpha(x)=True$, then $\operatorname{occ}_F(x)>q(n)$ and $\operatorname{occ}_F(\sim x)\leq q(n)$.

If $\alpha(x)=False$, then $\operatorname{occ}_F(\sim x)>q(n)$ and $\operatorname{occ}_F(x)\leq q(n)$.
\end{theorem}

\begin{proof}
Let $S_\alpha$ be the set of all possible PCNF clauses that are satisfied by $\alpha$. From the previous results, $|S_\alpha|=f(n)=3^n-2^n$. Since $\alpha$ satisfies $F$, every clause of $F$ belongs to $S_\alpha$. Therefore, $F\subseteq S_\alpha$, and exactly $f(n)-M$ clauses of $S_\alpha$ are absent from $F$.

Since $g(n)=f(n)-2^{n-1}$ and $M>g(n)$, we have $f(n)-M<2^{n-1}$. Consider a variable $x$ such that $\alpha(x)=True$. There are exactly $3^{n-1}$ possible PCNF clauses containing the literal $x$, since each of the remaining $n-1$ variables can occur positively, occur negatively, or not occur in the clause. Every one of these clauses is satisfied by $\alpha$ because it contains the true literal $x$. Therefore, all $3^{n-1}$ of these clauses belong to $S_\alpha$.

Since fewer than $2^{n-1}$ clauses of $S_\alpha$ are absent from $F$,

\begin{align*}
\operatorname{occ}_F(x)
&\geq 3^{n-1}-(f(n)-M)\\
&>3^{n-1}-2^{n-1}\\
&=q(n).
\end{align*}

Now consider the literal $\sim x$, which evaluates to False under $\alpha$. There are $3^{n-1}$ possible PCNF clauses containing $\sim x$. Exactly $2^{n-1}$ of these clauses are falsified by $\alpha$: for each of the remaining $n-1$ variables, we may either omit the variable or include the literal that evaluates to False under $\alpha$. Therefore, exactly $3^{n-1}-2^{n-1}=q(n)$ clauses in $S_\alpha$ contain $\sim x$. Since $F\subseteq S_\alpha$, $\operatorname{occ}_F(\sim x)\leq q(n)$. Thus, if $\alpha(x)=True$, then $\operatorname{occ}_F(x)>q(n)$ and $\operatorname{occ}_F(\sim x)\leq q(n)$.

The case where $\alpha(x)=False$ is symmetric. In that case, $\operatorname{occ}_F(\sim x)>q(n)$ and $\operatorname{occ}_F(x)\leq q(n)$. Therefore, the result holds for every variable. $\qed$
\end{proof}

The theorem gives a direct way to determine the value that every variable would have to receive in any satisfying truth assignment. For a variable $x$, if $\operatorname{occ}_F(x)>q(n)$, then any satisfying truth assignment must assign $x=True$. If $\operatorname{occ}_F(\sim x)>q(n)$, then any satisfying truth assignment must assign $x=False$. If both $\operatorname{occ}_F(x)$ and $\operatorname{occ}_F(\sim x)$ are greater than $q(n)$, the formula cannot be satisfiable. Likewise, if both are at most $q(n)$, the formula cannot be satisfiable. Otherwise, the literal occurrence counts determine one candidate truth assignment for the entire formula.

\subsection{A Complete Algorithm for the Natural Range of Unambiguous-SAT}

Based on the counting properties established above, we present Algorithm I, which determines satisfiability for Boolean formulas in PCNF within the natural range of Unambiguous-SAT.

\begin{algorithm}[H]
\caption{Algorithm I: An algorithm that determines satisfiability for Boolean formulas in PCNF in the natural range of Unambiguous-SAT}
\begin{algorithmic}[1]

\Require $F$ \Comment{List of clauses in PCNF}
\Ensure \{``Satisfiable'', ``Unsatisfiable'', ``Outside natural range''\}

\State $C \gets \{\}$ \Comment{Literal occurrence counts}
\State $X \gets \{\}$ \Comment{Set of variables occurring in $F$}
\State $M \gets 0$

\ForAll{$c \in F$}
    \State $M \gets M+1$

    \ForAll{$l \in c$}
        \State $x \gets$ variable corresponding to literal $l$

        \If{$x \notin X$}
            \State $X.add(x)$
            \State $C[x] \gets 0$
            \State $C[\sim x] \gets 0$
        \EndIf

        \State $C[l] \gets C[l]+1$
    \EndFor
\EndFor

\State $n \gets |X|$

\State $f \gets 3^n-2^n$
\State $g \gets 3^n-2^n-2^{n-1}$

\If{$M \leq g$ or $M > f$}
    \State \Return ``Outside natural range''
\EndIf

\State $q \gets 3^{n-1}-2^{n-1}$
\State $A \gets \{\}$ \Comment{Candidate truth assignment}

\ForAll{$x \in X$}

    \If{$C[x]>q$ and $C[\sim x]\leq q$}
        \State $A[x] \gets True$

    \ElsIf{$C[x]\leq q$ and $C[\sim x]>q$}
        \State $A[x] \gets False$

    \Else
        \State \Return ``Unsatisfiable''
    \EndIf

\EndFor

\ForAll{$c \in F$}
    \If{$c$ evaluates to False under $A$}
        \State \Return ``Unsatisfiable''
    \EndIf
\EndFor

\State \Return ``Satisfiable''

\end{algorithmic}
\end{algorithm}

\begin{theorem}
Algorithm I is sound and complete for Boolean formulas in PCNF in the natural range of Unambiguous-SAT.
\end{theorem}

\begin{proof}
Let $F$ be a Boolean formula in PCNF with $n$ variables and $M$ clauses such that $g(n)<M\leq f(n)$. Let $C[l]$ denote the occurrence count produced by the algorithm for the literal $l$.

We first prove soundness.

Suppose the algorithm outputs ``Satisfiable.'' The algorithm does so only after constructing a truth assignment $A$ and checking every clause of $F$ under $A$. Since every clause evaluates to True under $A$, the assignment $A$ satisfies $F$. Therefore, $F$ is satisfiable.

Now suppose the algorithm outputs ``Unsatisfiable.'' There are two possible cases. In the first case, the algorithm outputs ``Unsatisfiable'' while examining the occurrence counts of some variable $x$. This means that either $C[x]>q(n)$ and $C[\sim x]>q(n)$, or $C[x]\leq q(n)$ and $C[\sim x]\leq q(n)$. Suppose, for contradiction, that $F$ were satisfiable. By the preceding theorem, every satisfying truth assignment must satisfy exactly one of the following two conditions for $x$: $C[x]>q(n)$ and $C[\sim x]\leq q(n)$, or $C[x]\leq q(n)$ and $C[\sim x]>q(n)$. Therefore, neither of the conditions that caused the algorithm to output ``Unsatisfiable'' could occur. This is a contradiction. Thus, $F$ is unsatisfiable.

In the second case, the algorithm constructs a complete truth assignment $A$, but finds a clause of $F$ that evaluates to False under $A$. Suppose, for contradiction, that $F$ has a satisfying truth assignment $\alpha$. By the preceding theorem, for every variable $x$, the literal occurrence counts determine the value that $x$ must have under any satisfying truth assignment. Therefore, $A[x]=\alpha(x)$ for every variable $x$, and thus $A=\alpha$. However, at least one clause of $F$ evaluates to False under $A$. The same clause therefore evaluates to False under $\alpha$, contradicting the assumption that $\alpha$ satisfies $F$. Thus, $F$ is unsatisfiable.

As a result, whenever the algorithm outputs ``Satisfiable,'' the formula is satisfiable, and whenever it outputs ``Unsatisfiable,'' the formula is unsatisfiable. Therefore, the algorithm is sound.

We now prove completeness.

Suppose first that $F$ is satisfiable, and let $\alpha$ be a satisfying truth assignment. For every variable $x$, the preceding theorem gives one of the following two cases. If $\alpha(x)=True$, then $C[x]>q(n)$ and $C[\sim x]\leq q(n)$. Therefore, the algorithm assigns $A[x]=True$. If $\alpha(x)=False$, then $C[x]\leq q(n)$ and $C[\sim x]>q(n)$. Therefore, the algorithm assigns $A[x]=False$. Consequently, $A[x]=\alpha(x)$ for every variable $x$, and thus $A=\alpha$. Since $\alpha$ satisfies every clause of $F$, the final scan finds no clause that evaluates to False under $A$. Therefore, the algorithm outputs ``Satisfiable.''

Now suppose that $F$ is unsatisfiable. If, for some variable $x$, neither of the two literal-count conditions used by the algorithm is satisfied, then the algorithm outputs ``Unsatisfiable'' immediately. Otherwise, the algorithm constructs a complete truth assignment $A$. Since $F$ is unsatisfiable, $A$ cannot satisfy every clause of $F$. Therefore, at least one clause evaluates to False under $A$, and the final scan causes the algorithm to output ``Unsatisfiable.''

As a result, every satisfiable formula in the natural range is accepted as ``Satisfiable,'' and every unsatisfiable formula in the natural range is
accepted as ``Unsatisfiable.'' Therefore, the algorithm is complete.$\qed$
\end{proof}

\begin{theorem}
The preceding algorithm runs in $O(L)$ time, where $L$ denotes the total number of literal occurrences in the input Boolean formula $F$, assuming constant-time dictionary and set operations as well as unit-cost arithmetic.
\end{theorem}

\begin{proof}
The algorithm makes one scan of the input formula $F$ to determine the number of clauses, collect the variables, and count the occurrences of every literal. During this scan, each clause and each literal occurrence is examined exactly once. Therefore, this step requires $O(L)$ time.

The algorithm then computes $n$, $f(n)$, $g(n)$, and $q(n)$. These values depend only on the number of variables, and their computation requires at most $O(n)$ arithmetic operations. Since the number of variables is at most the size of the input formula, $n\leq L$, this step requires at most $O(L)$ time.

The algorithm next examines each variable exactly once. For each variable, it performs a constant number of dictionary lookups, comparisons, and
assignments. Since there are at most $L$ variables, this step requires $O(L)$ time.

Finally, the algorithm makes one additional scan of $F$ to evaluate the candidate truth assignment. Each clause and each literal occurrence is examined at most once, so this step also requires $O(L)$ time.

Therefore, the total running time is $O(L)+O(L)+O(L)+O(L)=O(L)$. Thus, the algorithm runs in $O(L)$ time with respect to the size of the
input Boolean formula $F$.$\qed$
\end{proof}

Note that the strict inequality $M>g(n)$ is what makes the algorithm possible. Since $g(n)=f(n)-2^{n-1}$, a formula at the first point in the natural range, $M=g(n)+1$, is missing at most $2^{n-1}-1$ clauses from the set of all clauses satisfied by any satisfying truth assignment. Consequently, a true literal must still occur at least $3^{n-1}-(2^{n-1}-1)=q(n)+1$ times, while its false complement can occur at most $q(n)$ times. Thus, even
at the lowest point in the natural range, the two cases remain separated.

\subsection{An Example}

We now apply the algorithm to an example that appeared in \cite{P23}. The following Boolean formula in PCNF has three variables and seventeen clauses:

\begin{align*}
F={}&(a)\wedge(\sim b)\wedge(\sim c)\wedge(a\vee b)
\wedge(a\vee\sim b)\wedge(\sim a\vee\sim b)\\
&\wedge(a\vee c)\wedge(a\vee\sim c)
\wedge(\sim a\vee\sim c)\wedge(b\vee c)
\wedge(\sim b\vee\sim c)\\
&\wedge(a\vee b\vee\sim c)
\wedge(a\vee\sim b\vee c)
\wedge(a\vee\sim b\vee\sim c)\\
&\wedge(\sim a\vee b\vee c)
\wedge(\sim a\vee b\vee\sim c)
\wedge(\sim a\vee\sim b\vee c).
\end{align*}

For this formula, $n=3$ and $M=17$. We have $f(3)=3^3-2^3=19$ and $g(3)=3^3-2^3-2^2=15$. Therefore, $15<17\leq19$, so the formula lies in the natural range. The algorithm computes $q(3)=3^2-2^2=5$. 

The literal occurrence counts are $\operatorname{occ}_F(a)=8, \operatorname{occ}_F(\sim a)=5,$ $\operatorname{occ}_F(b)=5,\operatorname{occ}_F(\sim b)=7,$ and $\operatorname{occ}_F(c)=5, \operatorname{occ}_F(\sim c)=7$. 

For the variable $a$, $\operatorname{occ}_F(a)=8>5$ and $\operatorname{occ}_F(\sim a)=5\leq5$. Therefore, any satisfying truth assignment would have to assign $a=True$.

For the variable $b$, $\operatorname{occ}_F(b)=5\leq5$ and $\operatorname{occ}_F(\sim b)=7>5$. Therefore, any satisfying truth assignment would have to assign $b=False$.

For the variable $c$, $\operatorname{occ}_F(c)=5\leq5$ and $\operatorname{occ}_F(\sim c)=7>5$. Therefore, any satisfying truth assignment would have to assign $c=False$.

Thus, the literal occurrence counts determine the only possible satisfying truth assignment: $a=True,\qquad b=False,\qquad c=False$.

The algorithm now evaluates $F$ under this assignment. In particular, the clause $(b\vee c)$ evaluates to False because both $b$ and $c$ are False.

Therefore, the candidate truth assignment does not satisfy $F$. Since the literal occurrence counts show that any satisfying truth assignment would have to be exactly this assignment, no satisfying truth assignment exists. The algorithm therefore correctly determines that $F$ is unsatisfiable.

\section{The Gamma Hierarchy and Latter Natural Ranges}

The functions $f(n)$ and $g(n)$ established in the preceding sections describe the last points of satisfiability and double satisfiability, respectively. We now investigate how these extremal clause counts generalize to arbitrary numbers of satisfying truth assignments. This leads to the Gamma hierarchy, which provides a common framework for characterizing the last points of Yes instances of various SAT problems and, in particular, for extending the notion of a natural range beyond Unambiguous-SAT.

\subsection{The Gamma Function and the Gamma Intervals}

\begin{definition}

Let $n\geq1$ and $1\leq s\leq2^n$. For a nonnegative integer $i$, let $w(i)$ denote the number of $1$'s in the binary representation of $i$, and define $H(s)=\sum_{i=0}^{s-1}2^{-w(i)}$, with $H(0)=0$. The Gamma function is defined as $\Gamma_n(s)=3^n-2^nH(s)=3^n-2^n\sum_{i=0}^{s-1}2^{-w(i)}$.

\end{definition}

The extremal counting problem underlying the following theorem is related to the face-isoperimetric results established in \cite{BR90}, where it was shown that initial segments of the binary ordering maximize the number of subcubes of each dimension contained within a subset of the Boolean hypercube of a prescribed cardinality. We provide a self-contained proof of the aggregate subcube counting bound and establish its relationship to the number of satisfying truth assignments of Boolean formulas in PCNF.

\begin{theorem}

Let $n\geq1$ and $1\leq s < 2^n$. Every Boolean formula in PCNF on $n$ variables having more than $\Gamma_n(s)$ clauses has at most $s-1$ satisfying truth assignments. Furthermore, there exists a Boolean formula in PCNF having exactly $\Gamma_n(s)$ clauses and exactly $s$ satisfying truth assignments. Thus, $\Gamma_n(s)$ is the exact last point of $s$-satisfiability.

\end{theorem}

\begin{proof}

For a nonnegative integer $i$, let $w(i)$ denote its binary Hamming weight. Define $G(r)=\sum_{i=0}^{r-1}2^{w(i)}$, with $G(0)=0$. We first establish the counting inequality $G(a+b)\geq G(a)+2G(b)$ for all integers $a\geq b\geq0$. Let $h(i)=2^{w(i)}$ and $W(a,b)=G(a+b)-G(a)$. Since $h(2i)=h(i)$ and $h(2i+1)=2h(i)$, we have $G(2r)=3G(r)$ and $G(2r+1)=3G(r)+h(r)$. We prove $W(a,b)\geq2G(b)$ whenever $a\geq b$, by induction on $b$.

The claim is immediate for $b=0$. For $b=1$, we have $W(a,1)=h(a)\geq2=2G(1)$ because $a\geq1$. Assume the claim holds for all smaller values of $b$. First suppose $b=2r$. If $a=2u$, then $u\geq r$ and $W(a,b)=3W(u,r)\geq6G(r)=2G(b)$. If $a=2u+1$, then $u\geq r$ and $W(a,b)=2W(u,r)+W(u+1,r)\geq6G(r)=2G(b)$. Now suppose $b=2r+1\geq3$. If $a=2u$, then $u\geq r+1$ and $W(a,b)=W(u,r+1)+2W(u,r)\geq2G(r+1)+4G(r)=2G(b)$. If $a=2u+1$, then $u\geq r$. When $u=r$, we have $a=b$, so $W(b,b)=G(2b)-G(b)=2G(b)$. When $u\geq r+1$, we obtain $W(a,b)=2W(u,r+1)+W(u+1,r)\geq4G(r+1)+2G(r)\geq2G(b)$. This completes the induction and establishes the counting inequality.

We now establish the required extremal bound directly for PCNF formulas. Identify the $2^n$ truth assignments with the binary vectors in $\{0,1\}^n$. Every nonempty PCNF clause corresponds uniquely to a proper subcube of $\{0,1\}^n$: its falsifying assignments are obtained by fixing the variables occurring in the clause to the values that make their literals False and leaving the remaining variables unrestricted. For the auxiliary counting argument, we also consider the full subcube, but it does not correspond to a permissible PCNF clause. For a subset $B\subseteq\{0,1\}^n$, let $K_n(B)$ denote the number of subcubes contained entirely in $B$, including subcubes of dimension zero. We prove by induction on $n$ that $K_n(B)\leq G(|B|)$. For $n=0$, the statement is immediate. Suppose it holds for $n-1$. Partition $B$ according to the value of the first variable, obtaining subsets $B_0$ and $B_1$ of $\{0,1\}^{n-1}$. Every subcube contained in $B$ either fixes the first variable to $0$, fixes it to $1$, or leaves it unrestricted. Consequently, $K_n(B)=K_{n-1}(B_0)+K_{n-1}(B_1)+K_{n-1}(B_0\cap B_1)$. Let $a=|B_0|$ and $b=|B_1|$, and assume without loss of generality that $a\geq b$. By the induction hypothesis, the monotonicity of $G$, and the counting inequality established above, we obtain $K_n(B)\leq G(a)+G(b)+G(|B_0\cap B_1|)\leq G(a)+2G(b)\leq G(a+b)=G(|B|)$. Thus the upper bound holds for every subset $B$.

We next show that this bound is attainable. Let $B=\{0,1,\ldots,r-1\}$, where the integers are represented as $n$-bit binary strings. For each $i\in B$, consider the subcubes whose largest vertex, in binary numerical order, is $i$. Every coordinate in which $i$ has value $0$ must be fixed to $0$, while each coordinate in which $i$ has value $1$ may either be fixed to $1$ or left unrestricted. Therefore exactly $2^{w(i)}$ subcubes have largest vertex $i$. Since every vertex of each such subcube is numerically at most $i$, all these subcubes are contained in $B$. Conversely, every subcube contained in $B$ has a unique largest vertex belonging to $B$. Hence $K_n(B)=\sum_{i=0}^{r-1}2^{w(i)}=G(r)$.

Now let $F$ be any PCNF formula on $n$ variables having at least $s$ distinct satisfying truth assignments. Choose a set $A$ of exactly $s$ such assignments and let $B=\{0,1\}^n\setminus A$. Every clause of $F$ must be satisfied by every assignment in $A$. Therefore its corresponding falsifying subcube is contained entirely in $B$. Since PCNF does not permit repeated clauses, the number of clauses in $F$ satisfies $M\leq K_n(B)\leq G(2^n-s)$.

To evaluate this bound, observe that $G(2^n)=3^n$. Moreover, for $0\leq i<s$, the $n$-bit representations of $i$ and $2^n-1-i$ are complementary, so $w(2^n-1-i)=n-w(i)$. Consequently, $G(2^n-s)=3^n-\sum_{i=0}^{s-1}2^{n-w(i)}=3^n-2^n\sum_{i=0}^{s-1}2^{-w(i)}=\Gamma_n(s)$. Thus every PCNF formula having at least $s$ satisfying truth assignments has at most $\Gamma_n(s)$ clauses. Equivalently, any PCNF formula having more than $\Gamma_n(s)$ clauses has at most $s-1$ satisfying truth assignments.

Finally, we establish attainability. Let $B=\{0,1,\ldots,2^n-s-1\}$ and let $A=\{0,1\}^n\setminus B$. Construct $F$ by including every distinct PCNF clause whose falsifying subcube is contained entirely in $B$. By the preceding counting argument, $F$ contains exactly $K_n(B)=G(2^n-s)=\Gamma_n(s)$ clauses. Every assignment in $A$ satisfies every clause of $F$, so $F$ has at least $s$ satisfying truth assignments. In fact, every assignment in $B$ falsifies the clause corresponding to its singleton subcube, so $F$ has exactly $s$ satisfying truth assignments.

Therefore $\Gamma_n(s)$ is the exact last point of $s$-satisfiability for Boolean formulas in PCNF. $\qed$

\end{proof}

In particular, the previously established functions $f(n)$ and $g(n)$ are special cases of the Gamma function: $\Gamma_n(1)=f(n)=3^n-2^n$ and $\Gamma_n(2)=g(n)=3^n-2^n-2^{n-1}$.

\begin{definition}

For $1\leq s<2^n$, the interval $\Gamma_n(s+1)<M\leq\Gamma_n(s)$ is called the Gamma interval of $s$-satisfiability, where $M$ is the number of clauses. Every Boolean formula in PCNF whose clause count belongs to this interval has at most $s$ satisfying truth assignments.

\end{definition}

Since $H(s+1)-H(s)=2^{-w(s)}>0$, the Gamma function is strictly decreasing in $s$. Moreover, $\Gamma_n(2^n)=0$ and $\Gamma_n(1)=f(n)$. Thus, the Gamma intervals partition the entire satisfiable clause count range $1\leq M\leq f(n)$. We refer to this collection of intervals as the Gamma hierarchy. The parameter $s$ of a Gamma interval specifies an attainable upper bound on the number of satisfying truth assignments; it does not imply that every formula within that interval has exactly $s$ satisfying truth assignments.

Moreover, the upper bound of $s$ satisfying truth assignments is attainable at every clause count within the corresponding Gamma interval. To establish this, let $r=2^n-s$. Since $\Gamma_n(s+1)=G(r-1)\geq r-1$, every clause count satisfying $\Gamma_n(s+1)<M\leq\Gamma_n(s)$ also satisfies $M\geq r$. Consider the extremal formula constructed in the proof of the Gamma theorem, which contains exactly $\Gamma_n(s)$ clauses and has exactly $s$ satisfying truth assignments. Retain the $r$ full length clauses corresponding to the $r$ falsifying truth assignments and retain any additional $M-r$ clauses from this formula. The resulting formula contains exactly $M$ clauses and preserves precisely the same set of satisfying truth assignments. Consequently, the maximum of $s$ satisfying truth assignments is attainable at every clause count within its Gamma interval.

\subsection{Yes Instances of Complete SAT Problems}

The Gamma hierarchy allows us to characterize SAT problems whose acceptance conditions depend on the number of satisfying truth assignments. In particular, the last point of Yes instances for a problem requiring at least $s$ satisfying truth assignments is $\Gamma_n(s)$. The same last point applies when the problem requires exactly $s$ satisfying truth assignments, since the Gamma theorem establishes exact attainment. Two important applications of this result are the canonical ${\bf C_{=}P}$-complete problem Exact-Half-SAT and the canonical ${\bf PP}$-complete problem Majority-SAT.

\begin{corollary}

For $n\geq1$, the last point of exactly half satisfiability for Boolean formulas in PCNF is $p(n)=\Gamma_n(2^{n-1})=3^{n-1}$. More precisely, $3^{n-1}$ is the greatest number of clauses for which a PCNF formula on $n$ variables can have exactly $2^{n-1}$ satisfying truth assignments.

\end{corollary}

\begin{proof}

By the Gamma theorem, the greatest number of clauses that can be simultaneously satisfied by $2^{n-1}$ distinct truth assignments is $\Gamma_n(2^{n-1})=3^n-2^nH(2^{n-1})$. Since the integers $0,1,\ldots,2^{n-1}-1$ range over all binary strings of length $n-1$, we have $H(2^{n-1})=\sum_{i=0}^{2^{n-1}-1}2^{-w(i)}=(1+\frac12)^{n-1}=(\frac32)^{n-1}$. Therefore, $\Gamma_n(2^{n-1})=3^n-2^n(\frac32)^{n-1}=3^n-2\cdot3^{n-1}=3^{n-1}$. Thus, if a PCNF formula has more than $3^{n-1}$ clauses, it cannot have $2^{n-1}$ distinct satisfying truth assignments.

It remains to show that the bound is attainable with exactly $2^{n-1}$ satisfying truth assignments. Fix a variable $x$. Form a PCNF formula consisting of every possible clause containing the literal $x$. For each of the remaining $n-1$ variables there are three possibilities in such a clause: the positive literal occurs, the negative literal occurs, or the variable does not occur. Hence the formula contains exactly $3^{n-1}$ clauses. Every truth assignment setting $x=True$ satisfies every clause of the formula, so at least $2^{n-1}$ truth assignments satisfy it. On the other hand, the unit clause $(x)$ is among the clauses of the formula. Therefore every truth assignment setting $x=False$ falsifies the formula. Consequently, the formula has exactly $2^{n-1}$ satisfying truth assignments. Thus, the last point of exactly half satisfiability is $p(n)=3^{n-1}$. $\qed$

\end{proof}

\begin{corollary}

For $n\geq2$, the last point of strictly majority satisfiability for Boolean formulas in PCNF is $q(n)=\Gamma_n(2^{n-1}+1)=3^{n-1}-2^{n-1}$. More precisely, $3^{n-1}-2^{n-1}$ is the greatest number of clauses for which a PCNF formula on $n$ variables can have more than $2^{n-1}$ satisfying truth assignments.

\end{corollary}

\begin{proof}

A Boolean formula has a strict majority of satisfying truth assignments if and only if it has at least $2^{n-1}+1$ satisfying truth assignments. Therefore, by the general extremal theorem, the last point of strict-majority satisfiability is $\Gamma_n(2^{n-1}+1)$. Since $w(2^{n-1})=1$, $H(2^{n-1}+1)=H(2^{n-1})+2^{-w(2^{n-1})}=(\frac32)^{n-1}+\frac12$. Consequently, $\Gamma_n(2^{n-1}+1)=3^n-2^n((\frac32)^{n-1}+\frac12)=3^{n-1}-2^{n-1}$.

Therefore, if a PCNF formula has more than $3^{n-1}-2^{n-1}$ clauses, it cannot have $2^{n-1}+1$ or more satisfying truth assignments and hence cannot have a strict majority of satisfying truth assignments. Conversely, by the general extremal theorem, there exists a PCNF formula with exactly $\Gamma_n(2^{n-1}+1)=3^{n-1}-2^{n-1}$ clauses having exactly $2^{n-1}+1$ satisfying truth assignments. Thus, strict majority satisfiability is attainable at this clause count. Therefore, the last point of strict majority satisfiability is $q(n)=3^{n-1}-2^{n-1}$. $\qed$

\end{proof}

\begin{table}[H]
\setlength{\belowcaptionskip}{0pt}

\centering

\renewcommand{\arraystretch}{1.2}

\setlength{\tabcolsep}{6pt}



\begin{tabular}{@{}ll@{\hspace{2pt}}c@{\hspace{8pt}}l@{}}

\hline

\noalign{\vskip 3pt}

\shortstack[l]{\textbf{Syntactic}\\\textbf{Complexity Class}} &

\shortstack[l]{\textbf{Complete}\\\textbf{SAT Problem}} &

\shortstack[c]{\textbf{Beginning of}\\\textbf{Yes Instances}} &

\shortstack[l]{\textbf{End of}\\\textbf{Yes Instances}} \\

\hline

${\bf NP}$ & SAT & $1$ & $\Gamma_n(1)=f(n)$ \\

${\bf CoNP}$ & UNSAT & $2$ & $m(n)=3^n-1$ \\

${\bf US}$\cite{BG82} & Unique-SAT & $1$ & $\Gamma_n(1)=f(n)$ \\

${\bf \oplus P}$\cite{PZ83} & Parity-SAT & $1$ & $\Gamma_n(1)=f(n)$ \\

${\bf PP}$\cite{S75}\cite{G77} & Majority-SAT & $1$ & $\Gamma_n(2^{n-1}+1)=q(n)$ \\

${\bf C_{=}P}$\cite{S75}\cite{W86} & Exact-Half-SAT & $1$ & $\Gamma_n(2^{n-1})=p(n)$ \\

${\bf MNS}$\cite{CP18} & Mersenne-Number-SAT & $1$ & $\Gamma_n(1)=f(n)$ \\

${\bf ES}$\cite{BHR00} & Power-of-Two-SAT & $1$ & $\Gamma_n(1)=f(n)$ \\

${\bf B_{|0|=|1|}P}$\cite{P26a} & ${\bf B_{|0|=|1|}P}$-SAT & $2$ & $\Gamma_n(2)=g(n)$ \\

${\bf B_{|0|>|1|}P}$\cite{P26a} & ${\bf B_{|0|>|1|}P}$-SAT & $2$ & $m(n)=3^n-1$ \\

${\bf B_{|0|<|1|}P}$ \cite{P26a}& ${\bf B_{|0|<|1|}P}$-SAT & $1$ & $\Gamma_n(1)=f(n)$ \\

${\bf B_{\oplus|0|}P}$\cite{P26a}\cite{P26b}\cite{P26c}  & ${\bf B_{\oplus|0|}P}$-SAT & $2$ & $m(n)=3^n-1$ \\

${\bf B_{\oplus|1|}P}$\cite{P26a}\cite{P26b}\cite{P26c}  & ${\bf B_{\oplus|1|}P}$-SAT & $1$ & $\Gamma_n(1)=f(n)$ \\

\noalign{\vskip 2pt}

\hline

\noalign{\vskip 2pt}

\end{tabular}


\caption{Yes instance endpoints for complete SAT problems associated with syntactic complexity classes in PCNF, with all variables occurring. The beginning denotes the smallest attainable clause count across admissible values of $n$, while the ending denotes the last possible clause count for the specified number of variables.}

\label{tab:syntactic-classes}

\end{table}

The Gamma theorem also enables us to establish the last points of Yes instances for several other canonical complete problems related to the satisfiability of Boolean formulas. For instance, SAT, Unique-SAT, Parity-SAT, Mersenne-Number-SAT, Power-of-Two-SAT, ${\bf B_{|0|<|1|}P}$-SAT, and ${\bf B_{\oplus|1|}P}$-SAT all admit formulas with exactly one satisfying truth assignment as Yes instances and exclude unsatisfiable formulas from their Yes instances, and therefore share the last point $f(n)=\Gamma_n(1)$. On the other hand, the last point of Yes instances for ${\bf B_{|0|=|1|}P}$-SAT is $g(n)=\Gamma_n(2)$, whereas the Yes instances of UNSAT, ${\bf B_{\oplus|0|}P}$-SAT, and ${\bf B_{|0|>|1|}P}$-SAT extend through $m(n)=3^n-1$, since these problems admit unsatisfiable formulas as Yes instances. These results, together with the last points established for Exact-Half-SAT and Majority-SAT, are summarized in Table~\ref{tab:syntactic-classes}.

\subsection{Yes Instances of Promise SAT Problems}

For a promise SAT problem, the number of satisfying truth assignments plays two distinct roles: it determines whether a formula satisfies the promise and, among formulas satisfying the promise, whether it is a Yes instance. To illustrate this distinction, Unique-SAT, associated with ${\bf US}$, and Unambiguous-SAT, associated with ${\bf UP}$, have the same Yes instances. A formula with more than one satisfying truth assignment is a No instance of Unique-SAT, whereas it lies outside the promise of Unambiguous-SAT.

The promise of Unambiguous-SAT can be generalized by allowing at most $k$ satisfying truth assignments, for a fixed positive integer $k$, as in Promise-UP$_k$-SAT. Of particular interest in this work is a formulation in which the promise bound depends on the number of Boolean variables rather than being fixed independently of the formula.

\begin{definition}

The Promise-UP$_n$-SAT problem is the problem of deciding whether a Boolean formula $F$ in CNF is satisfiable, given the promise that $F$ has at most $n$ satisfying truth assignments, where $n$ is the number of Boolean variables in $F$.

\end{definition}

\begin{table}[H]
\setlength{\belowcaptionskip}{0pt}

\centering

\renewcommand{\arraystretch}{1.2}

\setlength{\tabcolsep}{6pt}



\begin{tabular}{@{}ll@{\hspace{2pt}}c@{\hspace{8pt}}l@{}}

\hline

\noalign{\vskip 3pt}

\shortstack[l]{\textbf{Semantic}\\\textbf{Complexity Class}} &

\shortstack[l]{\textbf{Promise SAT}\\\textbf{Problem}} &

\shortstack[c]{\textbf{Beginning of}\\\textbf{Yes Instances}} &

\shortstack[l]{\textbf{End of}\\\textbf{Yes Instances}} \\

\hline

${\bf UP}$\cite{V76} & Unambiguous-SAT & $1$ & $\Gamma_n(1)=f(n)$ \\

${\bf UP_k}$\cite{B89} & Promise-UP$_k$-SAT & $1$ & $\Gamma_n(1)=f(n)$ \\

${\bf UP_n}^{*}$ & Promise-UP$_n$-SAT & $1$ & $\Gamma_n(1)=f(n)$ \\

${\bf FewP}$\cite{A86} & Promise-FewP-SAT & $1$ & $\Gamma_n(1)=f(n)$ \\

${\bf HalfP}$\cite{BB92} & Promise-Exact-Half-SAT & $1$ & $\Gamma_n(2^{n-1})=p(n)$ \\

${\bf RP}$\cite{G77} & Promise-Majority-SAT & $1$ & $\Gamma_n(2^{n-1}+1)=q(n)$ \\

${\bf EP}$\cite{BHR00} & Promise-$2^n$-SAT & $1$ & $\Gamma_n(1)=f(n)$ \\

${\bf MNP}$\cite{CP18} & Promise-${{2^n}{-1}}$-SAT & $1$ & $\Gamma_n(1)=f(n)$ \\

\noalign{\vskip 2pt}

\hline

\noalign{\vskip 2pt}

\end{tabular}


\caption{Yes instance endpoints for promise SAT problems associated with semantic complexity classes in PCNF, with all variables occurring. The beginning denotes the smallest attainable clause count across admissible values of $n$, while the ending denotes the last possible clause count for the specified number of variables. ${ }^{*}$The notation ${\bf UP}_n$ is used to denote a restricted formulation of ${\bf FewP}$ at the promise-problem level, where the number of satisfying truth assignments is bounded by the number of Boolean variables in the formula, rather than by an arbitrary polynomial in the input length.}

\label{tab:semantic-classes}

\end{table}

Unlike the fixed bound in Promise-UP$_k$-SAT, the bound in Promise-UP$_n$-SAT grows linearly with the number of variables. This places the problem between the fixed-bound formulations and the more general polynomially bounded promise associated with ${\bf FewP}$. Despite these differences, all of these upper-bound promise SAT problems admit formulas with exactly one satisfying truth assignment as Yes instances. Consequently, they share the last point $f(n)$, as reflected in Table~\ref{tab:semantic-classes}.

The promise SAT problems associated with ${\bf EP}$ and ${\bf MNP}$ restrict the number of satisfying truth assignments to either zero or a positive power of two and either zero or a positive Mersenne number, respectively. More precisely, their permitted numbers of satisfying truth assignments are $0$ or $2^j$, where $j\geq0$, and $0$ or $2^j-1$, where $j\geq1$, respectively. Since both problems admit formulas with exactly one satisfying truth assignment as Yes instances, they also share the last point $f(n)$.

The last points of Yes instances for Promise-Exact-Half-SAT and Promise-Majority-SAT coincide with those of Exact-Half-SAT and Majority-SAT, the canonical complete problems associated with the corresponding syntactic complexity classes ${\bf C_{=}P}$ and ${\bf PP}$, respectively. In Promise-Exact-Half-SAT, the number of satisfying truth assignments is promised to be either zero or exactly half of all possible truth assignments, whereas in Promise-Majority-SAT, it is promised to be either zero or strictly more than half. However, the last points of Yes instances do not necessarily characterize the ranges of clause counts over which the respective promises are guaranteed to hold. This distinction becomes particularly important when developing algorithms that rely upon the promise being guaranteed by the clause count alone.

\subsection{Natural Ranges of Promise SAT Problems}

The natural range of Unambiguous-SAT, established in \cite{P23}, is characterized by the fact that the clause count alone guarantees the promise of at most one satisfying truth assignment. The Gamma hierarchy enables us to extend this characterization to other upper-bound promise SAT problems.

Consider a promise of at most $k$ satisfying truth assignments, where $1\leq k<2^n-1$. By the Gamma theorem, every Boolean formula in PCNF having more than $\Gamma_n(k+1)$ clauses has at most $k$ satisfying truth assignments. Moreover, the bound is exact: at $M=\Gamma_n(k+1)$, there exists a formula with exactly $k+1$ satisfying truth assignments. By retaining one full-length clause of this extremal formula and deleting other clauses, we can obtain formulas on the same $n$ variables with any smaller positive clause count, all having at least $k+1$ satisfying truth assignments. Thus, within the satisfiable clause count range, the natural range corresponding to the promise of at most $k$ satisfying truth assignments is $\Gamma_n(k+1)<M\leq\Gamma_n(1)=f(n)$.

\begin{table}[H]
\setlength{\belowcaptionskip}{0pt}

\centering

\renewcommand{\arraystretch}{1.25}

\begin{tabular}{@{}l@{\hspace{14pt}}l@{\hspace{14pt}}l@{}}

\hline

\noalign{\vskip 4pt}

\shortstack[l]{\textbf{Promise SAT}\\\textbf{Problem}} &

\shortstack[l]{\textbf{Beginning of}\\\textbf{Natural Range}} &

\shortstack[l]{\textbf{End of}\\\textbf{Natural Range}} \\

\noalign{\vskip 4pt}

\hline

\noalign{\vskip 4pt}

Unambiguous-SAT & $\Gamma_n(2)+1=g(n)+1$ & $\Gamma_n(1)=f(n)$ \\

Promise-UP$_k$-SAT & $\Gamma_n(k+1)+1$ & $\Gamma_n(1)=f(n)$ \\

Promise-UP$_n$-SAT & $\Gamma_n(n+1)+1$ & $\Gamma_n(1)=f(n)$ \\

Promise-FewP-SAT & $\Gamma_n(b(n)+1)+1$ & $\Gamma_n(1)=f(n)$ \\

\noalign{\vskip 4pt}

\hline

\end{tabular}

\caption{Natural ranges of promise SAT problems in PCNF. Within each range, the clause count guarantees that the number of satisfying truth assignments does not exceed the corresponding promise bound. For Promise-FewP-SAT, $b(n)$ denotes a specified positive integer-valued polynomial bound. We consider admissible values of $n$ satisfying $1\leq k\leq n\leq b(n)<2^{n-1}$.}

\label{tab:natural-ranges}

\end{table}

Setting $k=1$ recovers the natural range of Unambiguous-SAT, while allowing the promise bound to depend on $n$ yields the natural range of Promise-UP$_n$-SAT. More generally, considering a formulation of Promise-FewP-SAT in which the upper bound on the number of satisfying truth assignments is specified by a polynomial $b(n)$ in the number of Boolean variables, its corresponding natural range is $\Gamma_n(b(n)+1)<M\leq f(n)$. These relationships are summarized in Table~\ref{tab:natural-ranges}.

An important consequence of this characterization is that the natural ranges are nested as the promise bound increases. In particular, the natural range of Promise-UP$_n$-SAT, $\Gamma_n(n+1)<M\leq f(n)$, encompasses the natural range of Unambiguous-SAT and the natural ranges of Promise-UP$_k$-SAT for $1\leq k\leq n$. Within the natural range of Promise-UP$_n$-SAT, there are $n$ Gamma intervals, each providing a more specific upper bound on the number of satisfying truth assignments of the formula.

\begin{figure}[H]
\setlength{\belowcaptionskip}{0pt}

\centering

\setlength{\unitlength}{0.72pt}

\begin{picture}(455,325)



\put(80,20){\line(0,1){31}}

\put(80,63){\line(0,1){91}}

\put(80,166){\line(0,1){50}}

\put(80,228){\line(0,1){67}}

\put(80,316){\makebox(0,0){\small Number of clauses}}


\put(75,20){\line(1,0){10}}

\put(69,20){\makebox(0,0)[r]{$1$}}

\put(75,117){\line(1,0){10}}

\put(69,117){\makebox(0,0)[r]{$q(n)$}}

\put(75,142){\line(1,0){10}}

\put(69,142){\makebox(0,0)[r]{$p(n)$}}

\put(75,187){\line(1,0){10}}

\put(69,187){\makebox(0,0)[r]{$\Gamma_n(n+1)$}}

\put(75,249){\line(1,0){10}}

\put(69,249){\makebox(0,0)[r]{$g(n)$}}

\put(75,272){\line(1,0){10}}

\put(69,272){\makebox(0,0)[r]{$f(n)$}}

\put(75,295){\line(1,0){10}}

\put(69,295){\makebox(0,0)[r]{$m(n)$}}


\put(166,20){\line(0,1){31}}

\put(166,63){\line(0,1){54}}

\put(266,20){\line(0,1){31}}

\put(266,63){\line(0,1){79}}

\put(380,20){\line(0,1){31}}

\put(380,63){\line(0,1){91}}

\put(380,166){\line(0,1){50}}

\put(380,228){\line(0,1){44}}


\put(166,117){\circle*{4}}

\put(266,142){\circle*{4}}

\put(380,272){\circle*{4}}


\put(80,57){\makebox(0,0){\small $/\!/$}}

\put(166,57){\makebox(0,0){\small $/\!/$}}

\put(266,57){\makebox(0,0){\small $/\!/$}}

\put(380,57){\makebox(0,0){\small $/\!/$}}


\put(80,160){\makebox(0,0){\small $/\!/$}}

\put(380,160){\makebox(0,0){\small $/\!/$}}


\put(80,222){\makebox(0,0){\small $/\!/$}}

\put(380,222){\makebox(0,0){\small $/\!/$}}


\put(120,262){\makebox(0,0)[l]{$\left.\rule{0pt}{10pt}\right\}$}}

\put(134,262){\makebox(0,0)[l]{\scriptsize \shortstack[l]{Natural Range of\\Unambiguous-SAT}}}

\put(94,232){\makebox(0,0)[l]{$\left.\rule{0pt}{34pt}\right\}$}}

\put(108,232){\makebox(0,0)[l]{\scriptsize \shortstack[l]{Natural Range of\\Promise-${\bf UP}_n$-SAT}}}


\put(166,130){\makebox(0,0){\scriptsize Majority-SAT}}

\put(266,155){\makebox(0,0){\scriptsize Exact-Half-SAT}}

\put(380,285){\makebox(0,0){\scriptsize Other SAT problems}}

\put(166,7){\makebox(0,0){\small ${\bf PP}$}}

\put(266,7){\makebox(0,0){\small ${\bf C_{=}P}$}}

\put(380,7){\makebox(0,0){\scriptsize Other complexity classes}}

\end{picture}

\caption{ Yes instance ranges for various satisfiability problems in PCNF. The canonical complete problems Majority-SAT and Exact-Half-SAT for complexity classes ${\bf PP}$ and ${\bf C_{=}P}$, respectively. The other SAT problems are the canonical complete problems associated with the complexity classes ${\bf \oplus P}$, ${\bf NP}$,  ${\bf US}$, ${\bf MNS}$, ${\bf ES}$,  ${\bf B_{|0|<|1|}P}$, and ${\bf B_{\oplus|1|}P}$. The third line schematically represents these other SAT problems. The natural ranges of Unambiguous-SAT and the natural range of Promise UP$_n$-SAT are also shown as braces. Note that the breaks indicate that vertical distances are not to scale.}

\label{fig:gamma-classes}

\end{figure}
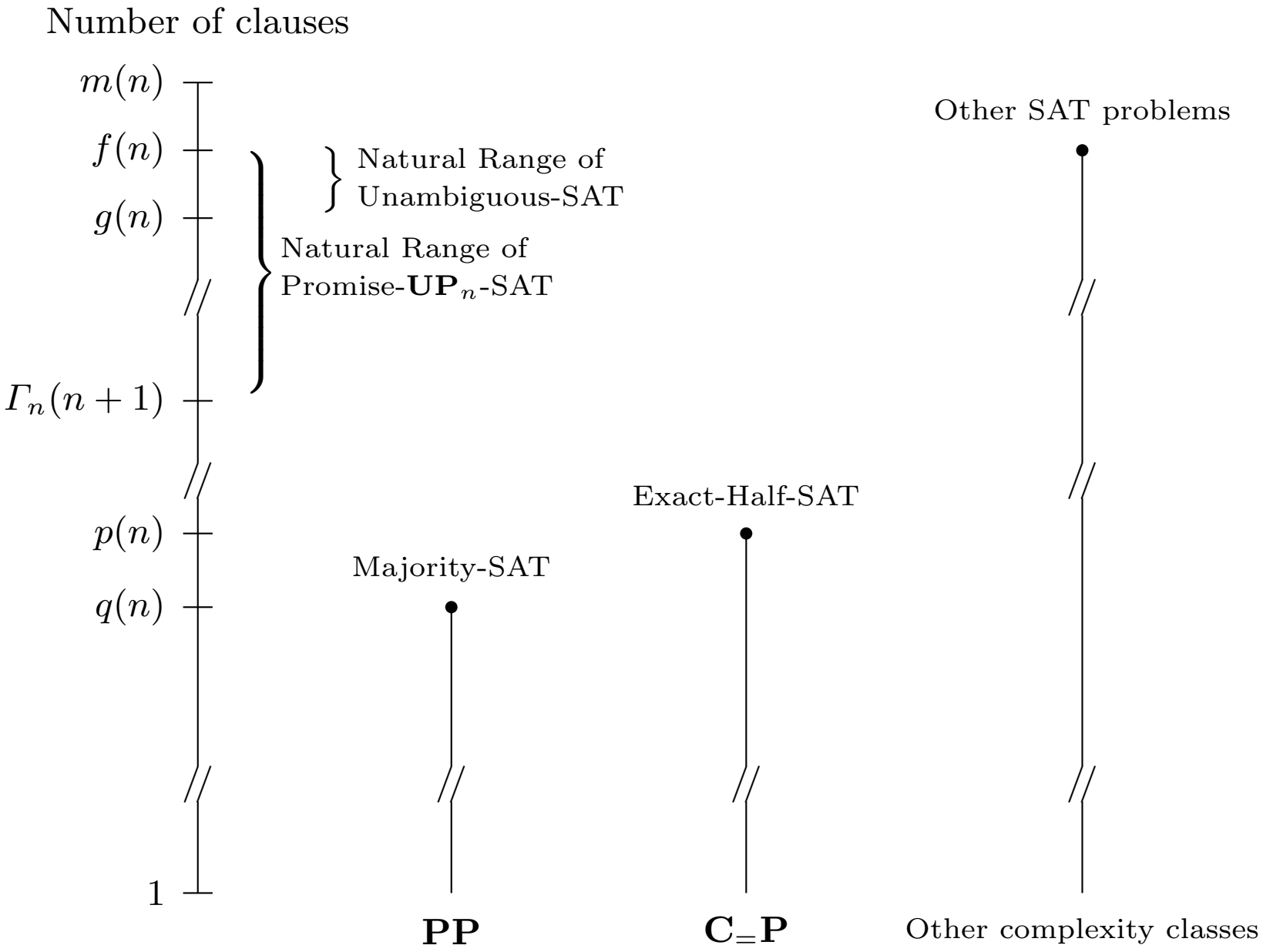

Figure~\ref{fig:gamma-classes} brings together the preceding results. 

For $n\geq4$, the upper endpoints of Majority-SAT and Exact-Half-SAT lie strictly below the natural ranges of Unambiguous-SAT and Promise-UP$_n$-SAT. The lower endpoints illustrated in the figure represent the smallest attainable clause counts across admissible values of $n$, rather than for every fixed value of $n$. This comparison highlights why the clause count regions relevant to different SAT problems need not coincide.

The characterization of the natural range of Promise-UP$_n$-SAT provides the basis for the following section. Rather than developing separate algorithms for each of its constituent Gamma intervals, we investigate the counting and structural properties that are common to these intervals and use them to develop a single sound and complete algorithm for the entire natural range.

\section{A Complete Algorithm for the Natural Range of the Promise-UP$_n$-SAT Problem}

The Gamma intervals established in the preceding section give a clause-count characterization of the natural range of the Promise-UP$_n$-SAT problem. Within this range, every PCNF formula on $n$ variables has at most $n$ satisfying truth assignments. We now develop a counting-based procedure that determines all satisfying assignments using signed-literal occurrence counts and recursive reductions to smaller Gamma intervals. For the boundary case $n=1$, we adopt the convention $\Gamma_0(1)=f(0)=0$.

\begin{definition}
Let $F$ be a Boolean formula in PCNF with $n$ variables and $M$ clauses. The clause-count range considered for the Promise-UP$_n$-SAT Problem is $\Gamma_n(n+1) < M\leq f(n)=\Gamma_n(1)$.

For every $M$ in this range, there exists a unique $s\in\{1,\ldots,n\}$ satisfying $\Gamma_n(s+1)<M\leq\Gamma_n(s)$. Every Boolean formula in PCNF in this Gamma interval has at most $s$ satisfying truth assignments. However, the actual number of satisfying truth assignments belongs to $\{0,1,\ldots,s\}$. The objective is to determine this number exactly.

For $1\leq s\leq n$, define $q_s(n)=\Gamma_{n-1}(s)=3^{n-1}-2^{n-1}H(s)$ and $\delta_s(n)=2^{n-1}(1-2^{1-w(s)})$. Since $H(s+1)-H(s)=2^{-w(s)}$, we have $\Gamma_n(s+1)-f(n-1)=2q_s(n)+\delta_s(n)$.
\end{definition}

\begin{theorem}
Let $F$ be a satisfiable Boolean formula in PCNF with $n$ variables and $M$ clauses satisfying $\Gamma_n(s+1)<M\leq\Gamma_n(s)$, where $1\leq s\leq n$. Then, for every variable $x$, $\operatorname{occ}_F(x)+\operatorname{occ}_F(\sim x)>2q_s(n)+\delta_s(n)$. Consequently, if there exists a variable $x$ such that $\operatorname{occ}_F(x)+\operatorname{occ}_F(\sim x)\leq2q_s(n)+\delta_s(n)$, then $F$ is unsatisfiable.
\end{theorem}

\begin{proof}
Let $\alpha$ be a satisfying truth assignment of $F$, and consider a variable $x$. The clauses containing neither $x$ nor $\sim x$ form a satisfiable PCNF formula on at most $n-1$ variables. Therefore at most $f(n-1)$ clauses of $F$ can omit $x$, and hence $\operatorname{occ}_F(x)+\operatorname{occ}_F(\sim x)\geq M-f(n-1)$. Since $M>\Gamma_n(s+1)$, we obtain $\operatorname{occ}_F(x)+\operatorname{occ}_F(\sim x)>\Gamma_n(s+1)-f(n-1)=2q_s(n)+\delta_s(n)$. The final statement is the contrapositive.$\qed$
\end{proof}

\begin{theorem}
Let $F$ be a Boolean formula in PCNF with $n$ variables and $M$ clauses satisfying $\Gamma_n(s+1)<M\leq\Gamma_n(s)$, where $1\leq s\leq n$, and let $\alpha$ be a satisfying truth assignment of $F$. For every variable $x$, let $t_x$ denote the literal associated with $x$ that evaluates to True under $\alpha$, and let $f_x$ denote the literal associated with $x$ that evaluates to False under $\alpha$. Exactly one of the following two cases holds.

Case 1: For every variable $x$, $\operatorname{occ}_F(f_x)\leq q_s(n)$. In this case, $\operatorname{occ}_F(t_x)>q_s(n)+\delta_s(n)$ for every variable $x$. Consequently, exactly one polarity of every variable has occurrence greater than $q_s(n)$, and this polarity is the one that evaluates to True under $\alpha$. Thus $\alpha$ is determined entirely by the literal occurrence counts.

Case 2: There exists a variable $x$ such that $\operatorname{occ}_F(f_x)>q_s(n)$.
\end{theorem}

\begin{proof}
The two cases are exhaustive. Suppose Case 1 holds. By the preceding theorem, $\operatorname{occ}_F(t_x)+\operatorname{occ}_F(f_x)>2q_s(n)+\delta_s(n)$. Since $\operatorname{occ}_F(f_x)\leq q_s(n)$, it follows that $\operatorname{occ}_F(t_x)>q_s(n)+\delta_s(n)\geq q_s(n)$. Thus exactly one polarity has occurrence greater than $q_s(n)$, namely the polarity that evaluates to True under $\alpha$. If Case 1 does not hold, then some False literal has occurrence greater than $q_s(n)$, which is Case 2.$\qed$
\end{proof}

\begin{theorem}
Let $F$ be a Boolean formula in PCNF with $n$ variables and $M$ clauses satisfying $\Gamma_n(s+1)<M\leq\Gamma_n(s)$, where $2\leq s\leq n$, and let $\alpha$ be a satisfying truth assignment of $F$. Let $l$ be a literal that evaluates to False under $\alpha$ and satisfies $\operatorname{occ}_F(l)>q_s(n)$. Construct $F_l$ by selecting every clause of $F$ containing $l$ and deleting $l$ from each selected clause. Then $F_l$ is a satisfiable Boolean formula in PCNF on exactly $n-1$ variables, and its number of clauses $M_l$ satisfies $\Gamma_{n-1}(s)<M_l\leq\Gamma_{n-1}(1)$. Consequently, there exists a unique $j\in\{1,\ldots,s-1\}$ such that $\Gamma_{n-1}(j+1)<M_l\leq\Gamma_{n-1}(j)$. Therefore $F_l$ belongs to a Gamma interval on $n-1$ variables whose parameter $j$ is strictly smaller than $s$.
\end{theorem}

\begin{proof}
Since $l$ evaluates to False under $\alpha$, every clause containing $l$ must contain another literal that evaluates to True under $\alpha$. Therefore deleting $l$ produces no empty clause, and the restriction of $\alpha$ to the remaining variables satisfies every clause of $F_l$. No duplicate clauses are produced, since two clauses that became identical after deleting $l$ would have been identical before the deletion. Thus $F_l$ is satisfiable and in PCNF, with $M_l=\operatorname{occ}_F(l)>q_s(n)=\Gamma_{n-1}(s)$. Since $F_l$ is satisfiable on at most $n-1$ variables, $M_l\leq f(n-1)=\Gamma_{n-1}(1)$.

It remains to show that $F_l$ contains exactly $n-1$ variables. Suppose instead that it contains at most $n-2$ variables. Then $M_l\leq f(n-2)$. For $n\geq4$, since $s\leq n\leq2^{n-2}$ and $H$ is increasing, $H(s)\leq H(2^{n-2})=(3/2)^{n-2}$. Hence $\Gamma_{n-1}(s)\geq3^{n-1}-2^{n-1}(3/2)^{n-2}=3^{n-2}>f(n-2)$, contradicting $M_l>\Gamma_{n-1}(s)$. The cases $n=2$ and $n=3$ follow by direct substitution. For $n=2$, we have $s=2$ and $\Gamma_1(2)=f(0)=0$. For $n=3$, the possible values are $s=2$ and $s=3$, giving $\Gamma_2(2)=3>f(1)=1$ and $\Gamma_2(3)=f(1)=1$, respectively. Hence, in every case, $M_l>\Gamma_{n-1}(s)\geq f(n-2)$, contradicting the assumption that $F_l$ contains at most $n-2$ variables. Therefore $F_l$ contains exactly $n-1$ variables.

Finally, the intervals $\Gamma_{n-1}(j+1)<M_l\leq\Gamma_{n-1}(j)$, for $1\leq j\leq s-1$, partition $\Gamma_{n-1}(s)<M_l\leq\Gamma_{n-1}(1)$. Therefore $F_l$ belongs to exactly one such Gamma interval with $j<s$.$\qed$
\end{proof}

Algorithm V employs a shared memoization table indexed by canonical representations of reduced Boolean formulas in PCNF. These representations are invariant under permutations of clauses and permutations of literals within clauses but preserve the identities of the Boolean variables. Consequently, identical reduced formulas obtained through different sequences of recursive reductions can share their previously computed sets of satisfying truth assignments without requiring any translation of variable identities.

\begin{algorithm}
\renewcommand{\thealgorithm}{V (Part I)}
\caption{Preprocessing and basic checks for the Natural Range of the Promise-UP$_n$-SAT Problem}
\begin{algorithmic}[1]
\Require $F$ \Comment{A Boolean formula in PCNF}
\Ensure All satisfying truth assignments of $F$, or ``Outside range''
\State $\mathit{Cache}\gets\emptyset$ \Comment{Shared table indexed by canonical clause sets}
\State \Return $\mathrm{Prepare}(F,\mathit{Cache})$
\Procedure{Prepare}{$F,\mathit{Cache}$}
    \If{$F\in\mathit{Cache}$}
        \State \Return $\mathit{Cache}[F]$
    \EndIf
    \State $M\gets0$; $X\gets\emptyset$
    \ForAll{clauses $c\in F$}
        \State $M\gets M+1$
        \ForAll{literals $l\in c$}
            \State $x\gets$ the variable corresponding to $l$
            \If{$x\notin X$}
                \State Insert $x$ into $X$.
                \State $\operatorname{occ}_F(x)\gets0$; $\operatorname{occ}_F(\sim x)\gets0$
            \EndIf
            \State $\operatorname{occ}_F(l)\gets\operatorname{occ}_F(l)+1$
        \EndFor
    \EndFor
    \State $n\gets|X|$
    \If{$n=0$}
        \State \Return ``Outside range''
    \EndIf
    \State Compute $\Gamma_n(1)=f(n)$.
    \For{$i=1$ to $n$}
        \State Compute $\Gamma_n(i+1)=\Gamma_n(i)-2^{n-w(i)}$.
    \EndFor
    \If{$M\leq\Gamma_n(n+1)$ or $M>f(n)$}
        \State \Return ``Outside range''
    \EndIf
    \State Determine the unique $s\in\{1,\ldots,n\}$ satisfying $\Gamma_n(s+1)<M\leq\Gamma_n(s)$ by binary search.
    \State $t\gets q_s(n)=\Gamma_{n-1}(s)$.
    \State $u\gets\delta_s(n)=2^{n-1}(1-2^{1-w(s)})$.
    \ForAll{variables $x\in X$}
        \If{$\operatorname{occ}_F(x)+\operatorname{occ}_F(\sim x)\leq2t+u$}
            \State $\mathit{Cache}[F]\gets\emptyset$
            \State \Return $\emptyset$
        \EndIf
    \EndFor
    \State \Return $\mathrm{Recover}(F,X,n,s,t,\operatorname{occ}_F,\mathit{Cache})$ \Comment{Call Part II}
\EndProcedure
\end{algorithmic}
\end{algorithm}

\begin{algorithm}
\renewcommand{\thealgorithm}{V (Part II)}
\caption{Exact recovery and recursive reductions for the Natural Range of the Promise-UP$_n$-SAT Problem}
\begin{algorithmic}[1]
\Require $F,X,n,s,t,\operatorname{occ}_F,\mathit{Cache}$ \Comment{Supplied by Part I}
\Ensure The complete set of satisfying truth assignments of $F$
\Procedure{Recover}{$F,X,n,s,t,\operatorname{occ}_F,\mathit{Cache}$}
    \State $S\gets\emptyset$; $A\gets\emptyset$; $\mathit{Defined}\gets\mathrm{True}$
    \ForAll{variables $x\in X$}
        \If{$\operatorname{occ}_F(x)>t$ and $\operatorname{occ}_F(\sim x)\leq t$}
            \State $A[x]\gets\mathrm{True}$
        \ElsIf{$\operatorname{occ}_F(\sim x)>t$ and $\operatorname{occ}_F(x)\leq t$}
            \State $A[x]\gets\mathrm{False}$
        \Else
            \State $\mathit{Defined}\gets\mathrm{False}$
        \EndIf
    \EndFor
    \If{$\mathit{Defined}=\mathrm{True}$}
        \If{every clause of $F$ evaluates to True under $A$}
            \State Insert $A$ into $S$.
        \EndIf
    \EndIf
    \If{$s=1$ or $|S|=s$}
        \State $\mathit{Cache}[F]\gets S$
        \State \Return $S$
    \EndIf
    \ForAll{literals $l$ with $\operatorname{occ}_F(l)>t$}
        \State $M_l\gets\operatorname{occ}_F(l)$.
        \If{$M_l>f(n-1)$ or the unit clause $(l)$ belongs to $F$}
            \State \textbf{continue}
        \EndIf
        \State Construct $F_l$ from clauses containing $l$, deleting $l$ from each.
        \If{$F_l$ contains an empty clause or does not contain exactly $n-1$ variables}
            \State \textbf{continue}
        \EndIf
        \State $S_l\gets\mathrm{Prepare}(F_l,\mathit{Cache})$ \Comment{Re-enter Part I}
        \ForAll{$\beta\in S_l$}
            \State $A\gets\beta$ \Comment{Construct a fresh candidate assignment}
            \State Assign the variable corresponding to $l$ in $A$ so that $l$ is False.
            \If{every clause of $F$ evaluates to True under $A$}
                \State Insert $A$ into $S$.
                \If{$|S|=s$}
                    \State $\mathit{Cache}[F]\gets S$
                    \State \Return $S$
                \EndIf
            \EndIf
        \EndFor
    \EndFor
    \State $\mathit{Cache}[F]\gets S$
    \State \Return $S$
\EndProcedure
\end{algorithmic}
\end{algorithm}

\begin{theorem}
Let $F$ be a Boolean formula in PCNF with $n$ variables and $M$ clauses satisfying $\Gamma_n(n+1)<M\leq f(n)$. Then Algorithm V is sound and complete: it returns exactly the set $S(F)$ of all satisfying truth assignments of $F$. Consequently, Algorithm V determines the exact value of $\#SAT(F)=|S(F)|$, regardless of whether $F$ attains the maximum number of satisfying truth assignments permitted by its Gamma interval.
\end{theorem}

\begin{proof}
Since $\Gamma_n(n+1)<M\leq f(n)=\Gamma_n(1)$ and the Gamma thresholds are strictly decreasing, there exists a unique $s\in\{1,\ldots,n\}$ satisfying $\Gamma_n(s+1)<M\leq\Gamma_n(s)$. Part I of Algorithm V determines this parameter from the clause count and computes $t=q_s(n)$ and $u=\delta_s(n)$. We prove the stronger statement that Algorithm V returns exactly the set of satisfying truth assignments for every PCNF formula satisfying $\Gamma_n(s+1)<M\leq\Gamma_n(s)$, where $1\leq s\leq n$, by strong induction on $s$ over all admissible numbers of variables.

Before proceeding with the induction, we observe that every recursive call executed by Algorithm V belongs to an admissible Gamma interval with a strictly smaller parameter, regardless of whether the corresponding reduced formula is satisfiable. Indeed, a recursive call is executed only when $M_l=\operatorname{occ}_F(l)>\Gamma_{n-1}(s)$, $M_l\leq f(n-1)$, and $F_l$ contains exactly $n-1$ variables. Consequently, there exists a unique $j\in\{1,\ldots,s-1\}$ satisfying $\Gamma_{n-1}(j+1)<M_l\leq\Gamma_{n-1}(j)$. Since $j<s\leq n$, we also have $j\leq n-1$. Thus every recursive call satisfies the conditions required by the induction hypothesis.

For $s=1$, let $\alpha$ be any satisfying truth assignment of $F$. Every literal that evaluates to False under $\alpha$ occurs in at most $f(n-1)=q_1(n)$ clauses. Hence Case 2 of the dichotomy theorem cannot occur. By Case 1, exactly one polarity of every variable has occurrence greater than $q_1(n)$, and this polarity evaluates to True under $\alpha$. Therefore Part II reconstructs $\alpha$ directly from the signed-literal occurrence counts and verifies it against every clause of $F$. Conversely, every assignment inserted into $S$ satisfies $F$ by explicit verification. If $F$ is unsatisfiable, no assignment can pass verification, and the algorithm returns the empty set. Thus Algorithm V is sound and complete when $s=1$.

Assume that the statement holds for every Gamma interval parameter smaller than $s$, where $2\leq s\leq n$, and consider a formula $F$ satisfying $\Gamma_n(s+1)<M\leq\Gamma_n(s)$. We first establish soundness. Part I may return the empty set if some variable $x$ satisfies $\operatorname{occ}_F(x)+\operatorname{occ}_F(\sim x)\leq2t+u$. By the total-occurrence theorem, this condition implies that $F$ is unsatisfiable. Otherwise, every assignment inserted into $S$ by Part II is explicitly verified against all clauses of $F$. Consequently, every returned assignment satisfies $F$, while the use of a set prevents duplicate counting. Cached results are also sound because they consist of results previously obtained by the same procedure.

For completeness, let $\alpha$ be an arbitrary satisfying truth assignment of $F$. By the dichotomy theorem, exactly one of two cases holds. In Case 1, every literal that evaluates to False under $\alpha$ has occurrence at most $q_s(n)=t$. The dichotomy theorem guarantees that exactly one polarity of every variable has occurrence greater than $t$, namely the polarity that evaluates to True under $\alpha$. Consequently, the direct-recovery stage constructs exactly $\alpha$. Since $\alpha$ satisfies $F$, verification succeeds and $\alpha$ is inserted into $S$.

In Case 2, there exists a literal $l$ that evaluates to False under $\alpha$ and satisfies $\operatorname{occ}_F(l)>t$. Algorithm V examines this literal during its recursive-reduction stage. By the recursive reduction theorem, the corresponding formula $F_l$, obtained by selecting every clause containing $l$ and deleting $l$, is satisfiable and contains exactly $n-1$ variables. Moreover, its clause count $M_l$ satisfies $\Gamma_{n-1}(j+1)<M_l\leq\Gamma_{n-1}(j)$ for a unique $j\in\{1,\ldots,s-1\}$. The preliminary pruning conditions do not discard this reduction because $F_l$ is satisfiable, contains no empty clause, has exactly $n-1$ variables, and satisfies $M_l\leq f(n-1)$. Furthermore, the unit clause $(l)$ cannot belong to $F$. The recursive call invokes Part I on $F_l$, which determines its own Gamma interval parameter $j$. Since $j<s$, the induction hypothesis applies, so the recursive procedure returns every satisfying truth assignment of $F_l$, including the restriction $\beta$ of $\alpha$ to the remaining $n-1$ variables. Part II extends $\beta$ by assigning the variable corresponding to $l$ the value that makes $l$ False, thereby reconstructing $\alpha$. Since $\alpha$ satisfies $F$, verification succeeds and $\alpha$ is inserted into $S$. Thus every satisfying truth assignment of $F$ is recovered.

Finally, the Gamma interval containing $F$ guarantees that $\#SAT(F)\leq s$. Since every member of $S$ satisfies $F$, reaching $|S|=s$ establishes that all satisfying truth assignments have already been recovered, so early termination preserves completeness. Memoization likewise preserves correctness because every cached entry contains the exact set computed for its reduced formula. Furthermore, every recursive reduction decreases the Gamma interval parameter from $s$ to some $j<s$, ensuring termination. Therefore Algorithm V is sound and complete for every $s\in\{1,\ldots,n\}$ and returns exactly $S(F)$ throughout $\Gamma_n(n+1)<M\leq f(n)$, determining $\#SAT(F)=|S(F)|$ exactly. $\qed$
\end{proof}

\begin{theorem}
Let $L$ denote the total number of literal occurrences in a Boolean formula $F$ in PCNF with $n$ variables and $M$ clauses satisfying $\Gamma_n(n+1)<M\leq f(n)$. Under unit-cost arithmetic and an implementation of the two-part Algorithm V using canonical representations and exact memoization of reduced formulas, the worst-case running time is $O(L^{3/2})$.
\end{theorem}

\begin{proof}
We first establish a relationship between $L$ and $n$. The collection of all nonempty PCNF clauses on $n$ variables contains $3^n-1$ distinct clauses and $2n3^{n-1}$ literal occurrences. Since $M>\Gamma_n(n+1)=3^n-2^nH(n+1)$, fewer than $2^nH(n+1)$ clauses are absent from $F$. Each absent clause contains at most $n$ literals. Therefore $L>2n3^{n-1}-n2^nH(n+1)$. Since $H(n+1)\leq n+1$, we obtain $L>n3^n(2/3-(n+1)(2/3)^n)$. The expression in parentheses approaches $2/3$ as $n$ increases. Together with $L\leq2n3^{n-1}$, this establishes $L=\Theta(n3^n)$. Consequently, $3^n=\Theta(L/n)$ and $n=O(\log L)$.

We next bound the total size of the recursive states. Every recursive reduction selects a signed literal, retains the clauses containing that literal, and deletes it. After any sequence of reductions, the resulting formula depends only on the set $P$ of selected signed literals, not on their selection order. Since each variable may contribute its positive polarity, its negative polarity, or neither polarity, there are at most $3^n$ possible anchor sets. Let $F_P$ denote the formula obtained by retaining the clauses containing every literal in $P$ and deleting those literals. The shared memoization table ensures that each distinct reduced formula is processed at most once.

We obtain an aggregate bound on the lengths of these reduced formulas. Consider an original clause $c$ containing $d$ literals. For every subset $P$ of its literals, the clause contributes $d-|P|$ literal occurrences to $F_P$. Summing over all such subsets gives $\sum_{P\subseteq c}(d-|P|)=d2^{d-1}$. Hence $\sum_P L(F_P)=\sum_{c\in F}|c|2^{|c|-1}$. Since there are at most $\binom{n}{d}2^d$ distinct PCNF clauses containing exactly $d$ literals, we obtain $\sum_P L(F_P)\leq\sum_{d=1}^{n}\binom{n}{d}2^d d2^{d-1}=2n5^{n-1}$. Thus the aggregate length of all possible reduced formulas is $O(n5^n)$.

We now bound the work performed at each recursive state. Let $F_P$ be a reduced formula with length $L(F_P)$. Part I computes its clause count, variable set, and signed-literal occurrence counts in $O(L(F_P))$ time. Computing the Gamma thresholds, determining the interval parameter, and applying the initial occurrence tests require at most $O(n)$ additional arithmetic operations. Part II constructs and verifies at most one direct candidate, examines at most $2n$ signed literals, and constructs the corresponding reduced formulas only when the preliminary pruning conditions are satisfied. Each recursive call returns at most $n$ satisfying truth assignments, so at most $O(n^2)$ candidate extensions require verification at a state. Each verification takes $O(L(F_P))$ time. Canonicalization can be implemented deterministically by assigning fixed indices to the original variables and ordering clauses according to their ternary incidence vectors, where each coordinate indicates the complemented form, the uncomplemented form, or the absence of the corresponding variable. Radix sorting provides a canonical ordering in $O(nM_P)$ time, where $M_P$ denotes the number of clauses in $F_P$. Exact memoization can then be implemented using a trie indexed by the resulting canonical representations. Since at most $2n$ reduced formulas are constructed at each state and each contains at most $M_P$ clauses, the total cost of constructing and canonicalizing these formulas, including memoization lookups, is bounded by $O(n^2L(F_P))$. Consequently, the nonrecursive work per state remains $O(n^2L(F_P))$.

Because memoization prevents repeated processing of identical reduced formulas, the total running time is bounded by summing the work over all distinct recursive states. Including constant overhead for state management, the aggregate-length bound gives $T(n)=O(n^2(3^n+n5^n))=O(n^3 5^n)$.

Let $a=\log_3 5$. Since $L=\Theta(n3^n)$, we have $5^n=(3^n)^a=O((L/n)^a)$. Therefore $T(n)=O(n^3(L/n)^a)=O(L^a n^{3-a})$. Substituting $n=O(\log L)$ yields $T(L)=O(L^{\log_3 5}(\log L)^{3-\log_3 5})$.

Finally, $\log_3 5<3/2$, and for every fixed positive $\varepsilon$, $(\log L)^c=O(L^\varepsilon)$ for any fixed $c>0$. In particular, $(\log L)^{3-\log_3 5}=O(L^{3/2-\log_3 5})$. It follows that $T(L)=O(L^{3/2})$, establishing the stated worst-case upper bound. $\qed$
\end{proof}

It is worth noting that the density of Boolean formulas in PCNF within the natural range of Promise-UP$_n$-SAT implies that $n=O(\log L)$. Consequently, straightforward exhaustive evaluation of all $2^n$ truth assignments also runs in polynomial time with respect to $L$ within this natural range, with an upper bound of $O(2^nL)=O(L^{1+\log_3 2})$. Algorithm V establishes a better worst-case upper bound of $O(L^{3/2})$ under the stated computational assumptions, while employing a fundamentally different mathematical framework based on signed-literal occurrence counts, Gamma bounds, and recursive reductions.

\subsection{An Example}

We illustrate the two-part Algorithm V for the Promise-UP$_n$-SAT Problem using a Boolean formula in PCNF with four variables and thirty-nine clauses. Consider the following formula $F$ on the variables $a,b,c,d$:

$F=(a\vee b)\wedge(\sim a\vee b)\wedge(a\vee b\vee c)\wedge(a\vee b\vee\sim c)\wedge(\sim a\vee b\vee c)\wedge(\sim a\vee b\vee\sim c)\wedge(a\vee b\vee d)\wedge(a\vee b\vee\sim d)\wedge(\sim a\vee b\vee d)\wedge(\sim a\vee b\vee\sim d)\wedge(a\vee c\vee d)\wedge(a\vee\sim c\vee\sim d)\wedge(\sim a\vee c\vee d)\wedge(\sim a\vee\sim c\vee\sim d)\wedge(a\vee b\vee c\vee d)\wedge(a\vee b\vee c\vee\sim d)\wedge(a\vee b\vee\sim c\vee d)\wedge(a\vee b\vee\sim c\vee\sim d)\wedge(a\vee\sim b\vee c\vee d)\wedge(a\vee\sim b\vee\sim c\vee\sim d)\wedge(\sim a\vee b\vee c\vee d)\wedge(\sim a\vee b\vee c\vee\sim d)\wedge(\sim a\vee b\vee\sim c\vee d)\wedge(\sim a\vee b\vee\sim c\vee\sim d)\wedge(\sim a\vee\sim b\vee c\vee d)\wedge(\sim a\vee\sim b\vee\sim c\vee\sim d)\wedge(b)\wedge(b\vee c)\wedge(b\vee\sim c)\wedge(b\vee d)\wedge(b\vee\sim d)\wedge(b\vee c\vee d)\wedge(b\vee c\vee\sim d)\wedge(b\vee\sim c\vee d)\wedge(b\vee\sim c\vee\sim d)\wedge(\sim b\vee c\vee d)\wedge(\sim b\vee\sim c\vee\sim d)\wedge(c\vee d)\wedge(\sim c\vee\sim d).$

The clauses are ordered according to their sets of variables. There are no clauses containing only $a$, only the pair $a,c$, or only the pair $a,d$, so the first clauses have variable set $\{a,b\}$. They are followed by the clauses on $\{a,b,c\}$, $\{a,b,d\}$, $\{a,c,d\}$, and $\{a,b,c,d\}$. The remaining clauses are similarly ordered beginning with the variable $b$.

Part I of Algorithm V begins by scanning $F$ and determining $n=4$, $M=39$, and the occurrence counts of every signed literal. It then computes the Gamma thresholds. We have $H(4)=1+\frac12+\frac12+\frac14=\frac94$, giving $\Gamma_4(4)=3^4-2^4H(4)=81-36=45$. Since $w(4)=1$, we obtain $H(5)=H(4)+2^{-w(4)}=\frac{11}{4}$ and $\Gamma_4(5)=3^4-2^4H(5)=81-44=37$. Therefore $37<39\leq45$, and Part I automatically determines the unique Gamma interval parameter $s=4$. Since $\Gamma_4(5)<M\leq f(4)=65$, the formula belongs to the permitted clause-count range.

Part I next computes $t=q_4(4)=\Gamma_3(4)=9$ and $u=\delta_4(4)=2^3(1-2^{1-w(4)})=0$. The signed-literal occurrence counts are $\operatorname{occ}_F(a)=13$, $\operatorname{occ}_F(\sim a)=13$, $\operatorname{occ}_F(b)=27$, $\operatorname{occ}_F(\sim b)=6$, $\operatorname{occ}_F(c)=15$, $\operatorname{occ}_F(\sim c)=15$, $\operatorname{occ}_F(d)=15$, and $\operatorname{occ}_F(\sim d)=15$. The combined occurrence counts for $a,b,c,d$ are respectively $26,33,30,30$. Since each exceeds $2t+u=18$, the initial unsatisfiability test does not cause the algorithm to halt. Part I therefore invokes Part II to recover the satisfying truth assignments.

Part II first attempts direct recovery using the signed-literal occurrence counts. This condition fails because both polarities of $a$, both polarities of $c$, and both polarities of $d$ occur more than $t=9$ times. Consequently, Part II proceeds to the recursive-reduction stage. For this illustration, consider an execution order in which the literals $a$ and $\sim a$ are examined first.

The literal $a$ has occurrence thirteen, which exceeds $t=9$ and does not exceed $f(3)=19$. The unit clause $(a)$ is absent from $F$, so the preliminary pruning conditions permit the reduction. Selecting the thirteen clauses containing $a$ and deleting $a$ from each produces

$F_a=(b)\wedge(b\vee c)\wedge(b\vee\sim c)\wedge(b\vee d)\wedge(b\vee\sim d)\wedge(b\vee c\vee d)\wedge(b\vee c\vee\sim d)\wedge(b\vee\sim c\vee d)\wedge(b\vee\sim c\vee\sim d)\wedge(\sim b\vee c\vee d)\wedge(\sim b\vee\sim c\vee\sim d)\wedge(c\vee d)\wedge(\sim c\vee\sim d).$

The reduced formula contains exactly three variables and thirteen clauses. Part II invokes Part I recursively on $F_a$. For this formula, $\Gamma_3(2)=15$ and $\Gamma_3(3)=11$, so $11<13\leq15$. Part I therefore determines $n=3$ and $s=2$, and computes $t=q_2(3)=\Gamma_2(2)=3$ and $u=\delta_2(3)=0$.

The signed-literal occurrence counts in $F_a$ are $\operatorname{occ}_{F_a}(b)=9$, $\operatorname{occ}_{F_a}(\sim b)=2$, $\operatorname{occ}_{F_a}(c)=5$, $\operatorname{occ}_{F_a}(\sim c)=5$, $\operatorname{occ}_{F_a}(d)=5$, and $\operatorname{occ}_{F_a}(\sim d)=5$. The combined occurrence counts exceed $2t+u=6$, so the initial unsatisfiability test passes. However, direct recovery again fails because both polarities of $c$ and $d$ have occurrence greater than $t=3$. Part II therefore examines the qualifying literals recursively. We consider $c$ followed by $\sim c$.

Selecting the five clauses of $F_a$ containing $c$ and deleting $c$ produces

$(F_a)_c=(b)\wedge(b\vee d)\wedge(b\vee\sim d)\wedge(\sim b\vee d)\wedge(d).$

This formula contains two variables and five clauses. Part I determines that $\Gamma_2(2)=3<5\leq\Gamma_2(1)=5$, so its Gamma interval parameter is $s=1$. It computes $t=q_1(2)=\Gamma_1(1)=1$ and $u=\delta_1(2)=0$. The occurrence counts are $\operatorname{occ}(b)=3$, $\operatorname{occ}(\sim b)=1$, $\operatorname{occ}(d)=3$, and $\operatorname{occ}(\sim d)=1$. Part II therefore constructs the direct candidate $(b=True,d=True)$, verifies that it satisfies every clause, and returns this unique satisfying truth assignment because $s=1$. Extending the assignment by making the anchor literal $c$ False gives $(b=True,c=False,d=True)$.

The recursive call on $F_a$ next considers $\sim c$. Selecting the five clauses containing $\sim c$ and deleting $\sim c$ produces

$(F_a)_{\sim c}=(b)\wedge(b\vee d)\wedge(b\vee\sim d)\wedge(\sim b\vee\sim d)\wedge(\sim d).$

This reduced formula also has two variables and five clauses, so Part I determines $s=1$. Part II recovers its unique satisfying truth assignment $(b=True,d=False)$. Extending this assignment by making the anchor literal $\sim c$ False gives $(b=True,c=True,d=False)$.

The recursive computation on $F_a$ has now recovered two distinct satisfying truth assignments, $(b=True,c=False,d=True)$ and $(b=True,c=True,d=False)$. Since the Gamma interval parameter for $F_a$ is $s=2$, the early-termination condition is satisfied. Part II stores the two assignments in the shared memoization table and returns without examining any remaining high-count literals.

Returning to the original formula, the anchor literal $a$ is made False. Algorithm V therefore obtains $(a=False,b=True,c=False,d=True)$ and $(a=False,b=True,c=True,d=False)$. Both assignments satisfy $F$, so they are inserted into the output set $S$.

The original call next examines $\sim a$, which also has occurrence thirteen. Selecting the clauses containing $\sim a$ and deleting $\sim a$ produces exactly the same reduced formula, $F_{\sim a}=F_a$. Since $F_a$ has already been processed, Part I retrieves its two satisfying truth assignments directly from the shared memoization table. No repeated recursive computation is necessary. Making the anchor literal $\sim a$ False gives $a=True$, producing the additional satisfying truth assignments $(a=True,b=True,c=False,d=True)$ and $(a=True,b=True,c=True,d=False)$. Both are verified against $F$ and inserted into $S$.

At this point, the output set contains four distinct satisfying truth assignments. Since the Gamma interval parameter for the original formula is $s=4$, the condition $|S|=s$ holds. The Gamma interval guarantees that $F$ cannot have more than four satisfying truth assignments. Algorithm V therefore terminates immediately, stores the result in the memoization table, and returns $S$ without examining the remaining high-count literals.

We can also verify completeness directly from the structure of $F$. The original formula contains every clause of $F_a$, so every satisfying truth assignment of $F$ must restrict to a satisfying truth assignment of $F_a$ on $b,c,d$. The two satisfying assignments of $F_a$ are $(b=True,c=False,d=True)$ and $(b=True,c=True,d=False)$. For either assignment, every clause of $F$ containing $a$ or $\sim a$ is satisfied regardless of the value assigned to $a$, because deleting that literal produces a clause belonging to $F_a$. Consequently, each satisfying assignment of $F_a$ extends to exactly two satisfying assignments of $F$.

Thus $F$ has exactly four satisfying truth assignments, and Algorithm V returns $|S|=\#SAT(F)=4$.

\section{A Conjecture on Counting-Based Algorithms for the Entire Gamma Hierarchy}

The results established in the preceding sections suggest the possibility of developing a more general algorithmic framework for determining the satisfying truth assignments of Boolean formulas in PCNF. The Gamma function partitions the entire satisfiable clause count range into intervals, each characterized by an upper bound on the number of satisfying truth assignments that a Boolean formula in PCNF can admit. Rather than attempting to develop a single algorithm applicable to all Boolean formulas in PCNF, one may consider developing a collection of algorithms, each designed to exploit the particular counting and structural properties associated with one or more Gamma intervals. The collection of these algorithms would collectively cover the entire Gamma hierarchy.

The algorithms developed for the natural ranges of Unambiguous-SAT and Promise-UP$_n$-SAT constitute initial results in this direction. In the earlier stages of this work, we developed separate algorithms for the natural ranges of Promise-UP$_2$-SAT, Promise-UP$_3$-SAT, and Promise-UP$_4$-SAT. However, further investigation of their underlying counting and structural properties enabled us to generalize these results to the entire natural range of Promise-UP$_n$-SAT. Consequently, the earlier algorithms for the natural ranges of Promise-UP$_2$-SAT, Promise-UP$_3$-SAT and Promise-UP$_4$-SAT were rendered unnecessary and subsequently removed from this work, which also explains why the resulting generalized algorithm retains the designation Algorithm V. More importantly, Algorithm V demonstrates that a single algorithm can cover $n$ distinct Gamma intervals by exploiting their common counting and structural properties. This observation motivates the possibility of covering the exponentially many Gamma intervals using a collection of algorithms whose number is polynomially bounded with respect to the number of variables. These results motivate the following conjecture.

\begin{conjecture}

There exists a collection of deterministic algorithms, $\mathcal{A}_1$, $\mathcal{A}_2$, $\mathcal{A}_3$, $\ldots$, $\mathcal{A}_t$, where $t$ is polynomially bounded with respect to the number of variables $n$, that collectively cover the entire Gamma hierarchy associated with Boolean formulas in PCNF. Each algorithm employs counting principles as its underlying mathematical framework, is sound and complete within its designated range of applicability, and determines the complete set of satisfying truth assignments in subexponential time with respect to the length of the input.\footnote{The Exponential Time Hypothesis (ETH) \cite{IP01} asserts that 3-SAT cannot be solved in $2^{o(n)}$ time, where $n$ is the number of variables. The Sparsification Lemma \cite{IPZ01} establishes that ETH also precludes subexponential-time algorithms for 3-SAT with respect to the number of clauses. Consequently, interpreting the input length $L$ as the total number of literal occurrences and assuming efficient algorithm selection, the realization of our conjecture with a uniform running-time bound of $2^{o(L)}$ throughout the Gamma hierarchy would contradict ETH.} \hfill$\lozenge$

\end{conjecture}

Determining the complete set of satisfying truth assignments, in the context of this conjecture, does not necessarily require their individual enumeration. Collections of satisfying truth assignments may instead be represented compactly by identifying common assignments to subsets of Boolean variables and other structural properties. Such representations must characterize the complete set of satisfying truth assignments exactly and enable its cardinality to be determined in polynomial time with respect to the length of the representation.

Under this conjecture, given an arbitrary Boolean formula $F$ in PCNF, one would first determine its number of variables $n$ and its number of clauses $M$. If $M>f(n)$, the formula would immediately be determined to be unsatisfiable. Otherwise, the unique Gamma interval $\Gamma_n(s+1)<M\leq\Gamma_n(s)$ containing $M$ would be identified. Since $\Gamma_n(s)=G(2^n-s)$ and $G$ satisfies the recurrence relations $G(2r)=3G(r)$ and $G(2r+1)=3G(r)+2^{w(r)}$, the Gamma interval can be determined in polynomial time with respect to $n$ through binary search. The corresponding algorithm $\mathcal{A}_i$ would then be selected and executed. The conjecture presupposes a uniform computational framework in which the algorithms can be effectively selected and executed within the claimed subexponential running-time bound. The polynomial bound on the number of algorithms reflects the objective of identifying common counting and structural properties across multiple Gamma intervals, rather than developing a separate algorithm for each of the exponentially many intervals. The development of Algorithm V demonstrates the feasibility of such a generalization within the natural range of Promise-UP$_n$-SAT.

We should note that during the exploratory phase of this work, we also identified several counting procedures that enable us to determine whether a Boolean formula in PCNF attains the maximum number of satisfying truth assignments permitted by its Gamma interval. These investigations provide further motivation for the conjecture by illustrating the applicability of different counting principles across various regions of the Gamma hierarchy.

The broader objective of this conjecture is to establish a mathematical and algorithmic framework in which different but complementary counting principles can be employed to determine the complete set of satisfying truth assignments of arbitrary Boolean formulas in PCNF. The realization of this objective requires identifying counting and structural properties whose algorithmic applicability collectively extends throughout the entire Gamma hierarchy.

\section{Conclusion}

In this work, we extended the previously established counting properties of Boolean formulas in PCNF beyond the natural range of Unambiguous-SAT. We introduced the Gamma function and established that it determines the exact last point of $s$-satisfiability for every possible positive number of satisfying truth assignments below $2^n$. The resulting Gamma hierarchy partitions the entire satisfiable clause count range into intervals, each characterized by an attainable upper bound on the number of satisfying truth assignments. This hierarchy provides a unified mathematical framework for establishing the natural ranges of various promise SAT problems and characterizing the clause count ranges of Yes-instances for SAT problems associated with various syntactic and semantic complexity classes.

We established a sound and complete algorithm for deciding Unambiguous-SAT within its natural range, which runs in linear time with respect to the length of the input under the stated computational assumptions. We subsequently generalized our counting-based approach to the natural range of Promise-UP$_n$-SAT, establishing additional counting properties and structural theorems that led to the development of Algorithm V. This algorithm is sound and complete, determines the exact number and the complete set of satisfying truth assignments, and runs in polynomial time with respect to the length of the input. The mathematical foundations of these algorithms arise from the combinatorial relationships between signed-literal occurrence counts, the number of variables, the number of clauses, and the corresponding Gamma bounds, rather than conventional satisfiability solving or model counting procedures.

The polynomial time solvability of the natural ranges of Unambiguous-SAT and Promise-UP$_n$-SAT raises an important question concerning the Valiant-Vazirani theorem \cite{VV85}. Although the Valiant-Vazirani reduction provides a randomized polynomial time reduction from SAT to Unambiguous-SAT, it does not guarantee that the resulting Boolean formulas belong to its natural range. Since we have established sound and complete polynomial time algorithms for the natural ranges of both Unambiguous-SAT and Promise-UP$_n$-SAT, it would suffice to develop a randomized polynomial time reduction from SAT into either of these natural ranges while preserving the required one-sided error guarantees. The existence of such a reduction would immediately imply that ${\bf NP}={\bf RP}$. Whether such a reduction can be established remains an open question.

Our exploratory investigations into maximum attainable satisfiability suggest that additional counting principles can be established and employed across different regions of the Gamma hierarchy. Moreover, the generalization of the earlier algorithms into Algorithm V demonstrates how common counting properties can eliminate the need for separate algorithms for individual Gamma intervals.

These observations motivate our conjecture that there exists a polynomially bounded collection of deterministic, sound and complete algorithms employing counting principles that collectively determine the complete set of satisfying truth assignments throughout the Gamma hierarchy in subexponential time with respect to the length of the input. Establishing additional counting principles, investigating their applicability across increasingly broader regions of the Gamma hierarchy, and developing compact representations that characterize collections of satisfying truth assignments and enable their exact cardinalities to be determined efficiently constitute natural directions for future research.

Ultimately, the objective of this research is to develop an alternative mathematical and algorithmic framework for satisfiability and exact model counting, in which the combinatorial relationships between clauses, variables, literals, and satisfying truth assignments form the foundation of the algorithms. The results established in this work constitute initial steps toward the realization of this objective.

\section{Acknowledgments}

The conversations with ChatGPT, developed by OpenAI \cite{OAI26}, concerning the extension of the work in \cite{P23} began on October 5, 2026. The algorithms for the natural ranges of Unambiguous-SAT, Promise-UP$_2$-SAT, Promise-UP$_3$-SAT, Promise-UP$_4$-SAT, and Promise-UP$_n$-SAT, as well as the Gamma function, the Gamma intervals, the Gamma hierarchy, and the conjecture presented in this work, were all derived by October 15, 2026.

Independently, revisions to \cite{P26c} were undertaken from October 16 through October 26, 2026.

Further conversations with ChatGPT were held from October 27 through November 25, 2026, with the objective of extending the counting principles underlying the algorithm for Promise-UP$_n$-SAT to broader regions of the Gamma hierarchy. These investigations involved clause extensions, variable projections, signed literal occurrence and higher order co-occurrence counts, clause support distributions, arithmetic encodings, and structural properties of satisfying and falsifying truth assignments. Several complete and partial counting procedures were developed, including those for deciding maximum attainable satisfiability, and extensive computational experiments were conducted to examine their applicability and limitations.

In late November, the author decided to exclude the earlier algorithms for Promise-UP$_2$-SAT, Promise-UP$_3$-SAT, and Promise-UP$_4$-SAT, since they are subsumed by the generalized algorithm for Promise-UP$_n$-SAT. The additional counting properties, structural results, and algorithmic approaches developed during the exploratory phase were also excluded from the present work to maintain its primary focus.

{
\raggedright
\bibliography{Beyond_The_Natural_Range_Of_Unambiguous_SAT8.bbl}

\begin{thebibliography}{BHR00}

\bibitem[P23]{P23}
Tayfun Pay. 
\newblock A Note On The Natural Range Of Unambiguous-SAT. 
\newblock computational complexity, cs.cc, arXiv,  2306.14779, ``https://arxiv.org/abs/2306.14779'', 2026. 

\bibitem[VV85]{VV85}
Leslie G. Valiant, and Vijay V. Vazirani. 
\newblock NP is as easy as detecting unique solutions. 
\newblock In Proceedings of the seventeenth annual ACM symposium on Theory of computing, 458--463, 1985. 

\bibitem[V76]{V76}
Leslie G. Valiant. 
\newblock Relative complexity of checking and evaluating. 
\newblock Information Processing Letters, 5:20--23, 1976.

\bibitem[Val79]{V79}
Leslie G. Valiant.
\newblock The complexity of computing the permanent.
\newblock Theoretical Computer Science, 8:189--201, 1979.

\bibitem[BL99]{BL99}
Elazar Birnbaum and Eliezer L. Lozinskii.
\newblock The Good Old Davis-Putnam Procedure Helps Counting Models.
\newblock Journal of Artificial Intelligence Research, 10, pp. 457--477, 1999.

\bibitem[BP00]{BP00}
Roberto J. Bayardo Jr. and Joseph Daniel Pehoushek.
\newblock Counting Models Using Connected Components.
\newblock Proceedings of the Seventeenth National Conference on Artificial Intelligence (AAAI), pp. 157--162, 2000.

\bibitem[SBBKP04]{SBBKP04}
Tian Sang, Fahiem Bacchus, Paul Beame, Henry A. Kautz, and Toniann Pitassi.
\newblock Combining Component Caching and Clause Learning for Effective Model Counting.
\newblock Proceedings of the Seventh International Conference on Theory and Applications of Satisfiability Testing (SAT), 2004.

\bibitem[D01]{D01}
Adnan Darwiche.
\newblock On the Tractable Counting of Theory Models and its Application to Truth Maintenance and Belief Revision.
\newblock Journal of Applied Non-Classical Logics, 11(1--2), pp. 11--34, 2001.

\bibitem[L92]{L92}
Eliezer L. Lozinskii.
\newblock Counting Propositional Models.
\newblock Information Processing Letters, 41(6), pp. 327--332, 1992.

\bibitem[I89]{I89}
Kazuo Iwama.
\newblock CNF-Satisfiability Test by Counting and Polynomial Average Time.
\newblock SIAM Journal on Computing, 18(2), pp. 385--391, 1989.

\bibitem[BR90]{BR90}
B\'ela Bollob\'as and Andrew J. Radcliffe.
\newblock Isoperimetric Inequalities for Faces of the Cube and the Grid.
\newblock European Journal of Combinatorics, 11(4), pp. 323--333, 1990.

\bibitem[A86]{A86}
E. Allender. 
\newblock The complexity of sparse sets in P. 
\newblock Structure in Complexity Theory, pages 1--11, 1986.

\bibitem[B89]{B89}
R. Beigel.
\newblock On the relativized power of additional accepting paths.
\newblock 4th Structure in Complexity Theory Conference, pages 216--224, 1989.

\bibitem[G77]{G77}
J. Gill.
\newblock Computational complexity of probabilistic Turing machines. 
\newblock SIAM Journal of Computing, 6:675--695, 1977.

\bibitem[BB92]{BB92}
A. Berthiaume and G. Brassard.
\newblock The quantum challenge to structural complexity theory.
\newblock Proceedings of Structure in Complexity Theory, pages 132--137, 1992.

\bibitem[BG82]{BG82}
A.~Blass and Y.~Gurevich.
\newblock On the unique satisfiability problem.
\newblock Information and control, 55:80--88, 1982.

\bibitem[PZ83]{PZ83}
C.H. Papadimitriou and S.~Zachos.
\newblock Two remarks on the power of counting.
\newblock Theoretical Computer Science, pages 269--275, 1983.

\bibitem[Sim75]{S75}
J.~Simon.
\newblock On Some Central Problems of Computational Complexity.
\newblock PhD thesis, Cornell University Ithaca, 1975.

\bibitem[W86]{W86}
K.W. Wagner.
\newblock The complexity of combinatorial problems with succinct input representation. 
\newblock Acta Informatica 23, 325-–356, 1986.

\bibitem[BHR00]{BHR00}
B.~Borchert, L.~Hemaspaandra, and J.~Rothe.
\newblock Restrictive acceptance suffices for equivalence problems.
\newblock LMS Journal of Computation and Mathematics, 3:86--95, 2000.

\bibitem[PC18]{CP18}
Tayfun Pay and James~L Cox.
\newblock An overview of some semantic and syntactic complexity classes.
\newblock Electronic Colloquium on Computational Complexity, TR18-166, 2018.

\bibitem[P26a]{P26a}
Tayfun Pay.
\newblock Bit-counting complexity classes. 
\newblock computational complexity, cs.cc, arXiv, 2606.04406,``https://arxiv.org/abs/2606.04406'', 2026.

\bibitem[P26b]{P26b}
Tayfun Pay.
\newblock Additional properties of parity based bit-counting complexity classes and hierarchies.
\newblock computational complexity, cs.cc, arXiv, 2607.04048, ``https://arxiv.org/abs/2607.04048'', 2026.

\bibitem[P26c]{P26c}
Tayfun Pay.
\newblock Even more properties of parity based bit-counting complexity classes. 
\newblock computational complexity, cs.cc, arXiv, 2608.04484, ``https://arxiv.org/abs/2608.04484'', 2026.

\bibitem[IP01]{IP01}
Russell Impagliazzo and Ramamohan Paturi.
\newblock On the Complexity of k-SAT.
\newblock Journal of Computer and System Sciences, 62(2), pp. 367--375, 2001.

\bibitem[IPZ01]{IPZ01}
Russell Impagliazzo, Ramamohan Paturi, and Francis Zane.
\newblock Which Problems Have Strongly Exponential Complexity?
\newblock Journal of Computer and System Sciences, 63(4), pp. 512--530, 2001.

\bibitem[OAI26]{OAI26}
OpenAI.
\newblock ChatGPT.
\newblock Large Language Model, \url{https://chatgpt.com/}, 2026.  

\end{thebibliography}
}

\end{document}